\pdfoutput=1
\documentclass{article}

\usepackage{PRIMEarxiv}

\usepackage[utf8]{inputenc}
\usepackage[T1]{fontenc}
\usepackage{amsmath}
\usepackage{booktabs}
\usepackage{tabularx}
\usepackage{float}
\usepackage{microtype}
\usepackage{graphicx}
\usepackage{xspace}
\xspaceaddexceptions{\%}
\usepackage[round]{natbib}
\usepackage{xurl}
\usepackage{hyperref}
\hypersetup{colorlinks=true, linkcolor=blue, citecolor=blue, urlcolor=blue}
\hypersetup{pdftitle={Feeling Heard by AI: Words, Votes, and Perceived Influence in AI-Mediated Group Deliberation},
  pdfauthor={Zihan Chen, Di Zhu, Lei Nico Zheng},
  pdfkeywords={AI-mediated communication, AI-mediated deliberation, large language models, perceived influence, voice, procedural justice}}
\graphicspath{{figures/}}

\newcommand{\NHumanSurveys}{18,785\xspace}
\newcommand{\NLinked}{18,682\xspace}
\newcommand{\NAIFour}{15,622\xspace}
\newcommand{\NDropVoters}{651\xspace}
\newcommand{\NDropDist}{621\xspace}
\newcommand{\NDropSingle}{19\xspace}
\newcommand{\NMain}{14,331\xspace}
\newcommand{\NMainRounds}{3,330\xspace}
\newcommand{\NMainGroups}{1,133\xspace}
\newcommand{\NMainPersons}{5,235\xspace}
\newcommand{\NMainWorkers}{3,075\xspace}
\newcommand{\NMainPidWorker}{4,097\xspace}
\newcommand{\NMainPidNoWorker}{1,138\xspace}
\newcommand{\NWorkerMultiGroup}{603\xspace}
\newcommand{\NMissingAgree}{84\xspace}
\newcommand{\NFinalPrefEval}{90.5\xspace}
\newcommand{\NMainQuestions}{2,018\xspace}
\newcommand{\NMainTopics}{105\xspace}
\newcommand{\BotBallotShare}{6.1\xspace}
\newcommand{\BotRoundShare}{26.2\xspace}
\newcommand{\MeanVoters}{4.7\xspace}
\newcommand{\FeltMain}{65.0\xspace}
\newcommand{\TopMain}{59.4\xspace}
\newcommand{\LastMain}{8.5\xspace}
\newcommand{\PivMain}{45.1\xspace}
\newcommand{\TieMain}{19.3\xspace}
\newcommand{\WinInSchulze}{99.7\xspace}
\newcommand{\EchoMean}{19.5\xspace}
\newcommand{\EchoMedian}{10.8\xspace}
\newcommand{\EchoSD}{25.9\xspace}
\newcommand{\EchoZero}{31.4\xspace}
\newcommand{\EchoAny}{68.6\xspace}
\newcommand{\EchoHalf}{10.8\xspace}
\newcommand{\DistMedian}{13\xspace}
\newcommand{\OwnWordsMedian}{60\xspace}
\newcommand{\StatementWordsMedian}{135\xspace}
\newcommand{\NEchoOther}{8,744\xspace}
\newcommand{\EchoOwnSub}{20.8\xspace}
\newcommand{\EchoOtherSub}{8.8\xspace}
\newcommand{\EchoRatio}{2.4\xspace}
\newcommand{\FeltBZero}{51.9\xspace}
\newcommand{\FeltBOne}{61.1\xspace}
\newcommand{\FeltBFour}{87.4\xspace}
\newcommand{\EchoBFourLo}{40\xspace}
\newcommand{\FeltRankOne}{66.3\xspace}
\newcommand{\FeltRankFour}{60.7\xspace}
\newcommand{\BinFEOne}{9.4\xspace}
\newcommand{\BinFETwo}{16.0\xspace}
\newcommand{\BinFEThree}{23.5\xspace}
\newcommand{\BinFEFour}{37.5\xspace}
\newcommand{\TEchoBThree}{12.3\xspace}
\newcommand{\TEchoSEThree}{0.4\xspace}
\newcommand{\TEchoBFour}{9.9\xspace}
\newcommand{\TEchoBFive}{10.7\xspace}
\newcommand{\TEchoBSix}{8.4\xspace}
\newcommand{\TTopBThree}{2.4\xspace}
\newcommand{\TTopSEThree}{1.0\xspace}
\newcommand{\TPivBThree}{1.8\xspace}
\newcommand{\TPivSEThree}{1.4\xspace}
\newcommand{\TPivBFour}{0.0\xspace}
\newcommand{\TPivSEFour}{1.3\xspace}
\newcommand{\TAgreeBFour}{11.3\xspace}
\newcommand{\TopPerSD}{1.2\xspace}
\newcommand{\PivPerSD}{0.9\xspace}
\newcommand{\EchoIQR}{11.9\xspace}
\newcommand{\EchoPQ}{0.0\xspace}
\newcommand{\EchoPQQ}{25.0\xspace}
\newcommand{\CLogitEchoOR}{2.04\xspace}
\newcommand{\CLogitTopOR}{1.12\xspace}
\newcommand{\CLogitN}{12,018\xspace}
\newcommand{\CLogitStrata}{2,740\xspace}
\newcommand{\CLBootDraws}{500\xspace}
\newcommand{\CLBootOK}{500\xspace}
\newcommand{\CLBootSeed}{20261112\xspace}
\newcommand{\CLogitEchoLo}{1.92\xspace}
\newcommand{\CLogitEchoHi}{2.17\xspace}
\newcommand{\CLogitTopLo}{1.01\xspace}
\newcommand{\CLogitTopHi}{1.23\xspace}
\newcommand{\NTie}{2,767\xspace}
\newcommand{\NTieRounds}{678\xspace}
\newcommand{\TieTwo}{76.0\xspace}
\newcommand{\NTieZeroInside}{10\xspace}
\newcommand{\TieIncompatShare}{1.8\xspace}
\newcommand{\NTieIncompat}{12\xspace}
\newcommand{\NTieIncompatResp}{46\xspace}
\newcommand{\NTieOutside}{2\xspace}
\newcommand{\ShareEchoVaries}{37.3\xspace}
\newcommand{\ShareTopVaries}{74.8\xspace}
\newcommand{\MeanEchoRange}{20.5\xspace}
\newcommand{\TieFirstShare}{54.3\xspace}
\newcommand{\TieFirstExp}{49.9\xspace}
\newcommand{\TieFirstP}{0.058\xspace}
\newcommand{\NTieTwoWay}{514\xspace}
\newcommand{\LEchoBOne}{6.7\xspace}
\newcommand{\LEchoSEOne}{2.7\xspace}
\newcommand{\LEchoLoOne}{1.4\xspace}
\newcommand{\LEchoHiOne}{12.0\xspace}
\newcommand{\LTopBOne}{3.1\xspace}
\newcommand{\LTopSEOne}{2.2\xspace}
\newcommand{\LTopLoOne}{$-$1.2\xspace}
\newcommand{\LTopHiOne}{7.5\xspace}
\newcommand{\LTopBThree}{0.39\xspace}
\newcommand{\LEchoBSix}{6.5\xspace}
\newcommand{\LTopBSix}{3.2\xspace}
\newcommand{\LContrastB}{3.5\xspace}
\newcommand{\LContrastSE}{3.7\xspace}
\newcommand{\RIDraws}{10,000\xspace}
\newcommand{\RISeed}{20261113\xspace}
\newcommand{\RIEchoPUnif}{0.019\xspace}
\newcommand{\RITopPUnif}{0.142\xspace}
\newcommand{\RINUnif}{2,758\xspace}
\newcommand{\RIElectUnif}{676\xspace}
\newcommand{\RIEchoPBallot}{0.029\xspace}
\newcommand{\RITopPBallot}{0.141\xspace}
\newcommand{\RINBallot}{2,721\xspace}
\newcommand{\RIElectBallot}{666\xspace}
\newcommand{\SetAISim}{57.4\xspace}
\newcommand{\SetAIOvB}{5.3\xspace}
\newcommand{\SetAIOvSE}{0.2\xspace}
\newcommand{\SetHMN}{1,799\xspace}
\newcommand{\SetHMSim}{12.7\xspace}
\newcommand{\SetPeerN}{888\xspace}
\newcommand{\SetPeerSim}{8.8\xspace}
\newcommand{\SetPeerFelt}{47.3\xspace}
\newcommand{\SetPeerOvB}{2.2\xspace}
\newcommand{\SetPeerOvSE}{2.2\xspace}
\newcommand{\SetPeerRounds}{246\xspace}
\newcommand{\SetAITopJB}{2.3\xspace}
\newcommand{\SetHMTopJB}{11.2\xspace}
\newcommand{\SetHMTopJSE}{5.0\xspace}
\newcommand{\SetPeerTopJB}{20.5\xspace}
\newcommand{\SetPeerTopJSE}{5.3\xspace}
\newcommand{\PeerFeltAuthor}{92.6\xspace}
\newcommand{\PoolPeerTopDiffB}{18.2\xspace}
\newcommand{\PoolPeerTopDiffSE}{5.4\xspace}
\newcommand{\PoolPeerOvDiffB}{$-$3.2\xspace}
\newcommand{\PoolPeerOvDiffSE}{2.2\xspace}
\newcommand{\SetHMRounds}{397\xspace}
\newcommand{\HMEchoB}{9.4\xspace}
\newcommand{\HMEchoSE}{1.2\xspace}
\newcommand{\HMEchoIntB}{$-$5.0\xspace}
\newcommand{\HMEchoIntSE}{3.8\xspace}
\newcommand{\VoteLossBAbs}{2.9\xspace}
\newcommand{\VoteLossSE}{0.6\xspace}
\newcommand{\VLZeroFelt}{66.4\xspace}
\newcommand{\VLZeroShare}{81.2\xspace}
\newcommand{\VLThreeFelt}{43.5\xspace}
\newcommand{\VLThreeShare}{2.2\xspace}
\newcommand{\TopDissimB}{0.6\xspace}
\newcommand{\TopDissimLo}{$-$1.2\xspace}
\newcommand{\TopDissimHi}{2.3\xspace}
\newcommand{\SimPTen}{27.2\xspace}
\newcommand{\SimPNinety}{92.4\xspace}
\newcommand{\TopSimLosers}{57.8\xspace}
\newcommand{\OFeltEchoB}{12.3\xspace}
\newcommand{\OFeltEchoSE}{0.4\xspace}
\newcommand{\OFeltTopB}{2.4\xspace}
\newcommand{\OFeltTopSE}{1.0\xspace}
\newcommand{\OBestEchoB}{1.7\xspace}
\newcommand{\OBestEchoSE}{0.5\xspace}
\newcommand{\OBestTopB}{7.7\xspace}
\newcommand{\OBestTopSE}{1.1\xspace}
\newcommand{\OPrefEchoB}{1.2\xspace}
\newcommand{\OPrefEchoSE}{0.6\xspace}
\newcommand{\OPrefTopB}{15.6\xspace}
\newcommand{\OPrefTopSE}{1.5\xspace}
\newcommand{\OCloserEchoB}{$-$2.8\xspace}
\newcommand{\OCloserTopB}{5.2\xspace}
\newcommand{\OPressEchoBAbs}{1.3\xspace}
\newcommand{\OPressMean}{4.7\xspace}
\newcommand{\StackBestEchoDiffB}{10.6\xspace}
\newcommand{\StackBestEchoDiffSE}{0.6\xspace}
\newcommand{\StackBestTopDiffBAbs}{5.3\xspace}
\newcommand{\StackBestTopDiffSE}{1.3\xspace}
\newcommand{\StackPrefEchoDiffB}{11.6\xspace}
\newcommand{\StackPrefEchoDiffSE}{0.8\xspace}
\newcommand{\StackPrefTopDiffBAbs}{13.6\xspace}
\newcommand{\StackPrefTopDiffSE}{2.2\xspace}
\newcommand{\NMinorityKnown}{11,712\xspace}
\newcommand{\MinorityShare}{17.7\xspace}
\newcommand{\FeltMinority}{49.8\xspace}
\newcommand{\FeltMajority}{70.3\xspace}
\newcommand{\EchoMinority}{16.0\xspace}
\newcommand{\EchoMajority}{21.0\xspace}
\newcommand{\MinGapBAbs}{18.5\xspace}
\newcommand{\MinGapSE}{1.5\xspace}
\newcommand{\MinGapAgreeBAbs}{7.8\xspace}
\newcommand{\MinShareExplained}{9.2\xspace}
\newcommand{\MinEchoIntB}{9.8\xspace}
\newcommand{\MinEchoIntSE}{1.4\xspace}
\newcommand{\MinRawGapAbs}{20.6\xspace}
\newcommand{\MinIntCtrlB}{6.0\xspace}
\newcommand{\MinAnyMajB}{19.2\xspace}
\newcommand{\MinAnyIntB}{4.1\xspace}
\newcommand{\MinAnyIntSE}{2.9\xspace}
\newcommand{\MinAnyMinB}{23.3\xspace}
\newcommand{\NMinGroups}{1,127\xspace}
\newcommand{\NMinUnclassified}{2,619\xspace}
\newcommand{\EchoOtherCtrlB}{$-$0.6\xspace}
\newcommand{\EchoOtherCtrlSE}{2.0\xspace}
\newcommand{\SemAloneB}{9.9\xspace}
\newcommand{\EchoWithBothB}{10.1\xspace}
\newcommand{\DTopB}{7.2\xspace}
\newcommand{\DTopSE}{2.5\xspace}
\newcommand{\DTopMean}{18.1\xspace}
\newcommand{\DTopSD}{25.4\xspace}
\newcommand{\DTopPerTen}{0.72\xspace}
\newcommand{\DTopPerSD}{1.83\xspace}
\newcommand{\DTopShareZero}{64.4\xspace}
\newcommand{\DTopNeg}{1\xspace}
\newcommand{\RobEchoMin}{8.6\xspace}
\newcommand{\RobEchoMax}{13.5\xspace}
\newcommand{\RobTopMax}{3.7\xspace}
\newcommand{\CohortEchoMin}{11.4\xspace}
\newcommand{\CohortEchoMax}{15.3\xspace}
\newcommand{\CritFeltWith}{66.9\xspace}
\newcommand{\CritFeltWithout}{66.7\xspace}
\newcommand{\CritSawB}{0.2\xspace}
\newcommand{\CritSawSE}{2.7\xspace}
\newcommand{\ExampleEchoA}{47\xspace}
\newcommand{\ExampleEchoB}{0\xspace}
\newcommand{\AUCEcho}{0.64\xspace}
\newcommand{\AUCTop}{0.52\xspace}
\newcommand{\AUCPiv}{0.51\xspace}
\newcommand{\PosLeadYes}{5.9\xspace}
\newcommand{\PosLeadNo}{2.4\xspace}
\newcommand{\DecisiveShare}{27.8\xspace}
\newcommand{\DecisiveB}{4.2\xspace}
\newcommand{\DecisiveSE}{1.2\xspace}
\newcommand{\EchoAgLowB}{20.8\xspace}
\newcommand{\EchoAgLowSE}{2.8\xspace}
\newcommand{\EchoAgLowFelt}{33.0\xspace}
\newcommand{\EchoAgFiveB}{13.6\xspace}
\newcommand{\EchoAgFiveSE}{2.3\xspace}
\newcommand{\EchoAgSixB}{10.1\xspace}
\newcommand{\EchoAgSixSE}{0.9\xspace}
\newcommand{\EchoAgSevenB}{7.9\xspace}
\newcommand{\EchoAgSevenSE}{0.7\xspace}
\newcommand{\EchoFinalGivenFirstB}{8.8\xspace}
\newcommand{\EchoFinalGivenFirstSE}{0.8\xspace}
\newcommand{\EchoFirstB}{3.9\xspace}
\newcommand{\EchoFirstSE}{0.8\xspace}
\newcommand{\EchoFinalGivenFirstPidB}{8.5\xspace}
\newcommand{\EchoFirstPidB}{2.6\xspace}
\newcommand{\EchoSameShare}{72.5\xspace}
\newcommand{\EchoGainShare}{19.4\xspace}
\newcommand{\EchoLossShare}{8.1\xspace}
\newcommand{\EchoFirstMean}{18.5\xspace}
\newcommand{\NCritWords}{14,057\xspace}
\newcommand{\CritWordsMedian}{6\xspace}
\newcommand{\CritAnyShare}{14.0\xspace}
\newcommand{\CritAnyB}{5.8\xspace}
\newcommand{\CritAnySE}{1.3\xspace}
\newcommand{\CritAnyAgB}{5.2\xspace}
\newcommand{\CritAnyPidB}{4.1\xspace}
\newcommand{\CritAnyPidSE}{1.5\xspace}
\newcommand{\CritAnyBestB}{$-$0.3\xspace}
\newcommand{\CritAnyBestSE}{1.4\xspace}
\newcommand{\CritStackDiffB}{6.0\xspace}
\newcommand{\CritStackDiffSE}{1.7\xspace}
\newcommand{\CritAnyShareWith}{11.4\xspace}
\newcommand{\CritAnyShareWithout}{15.5\xspace}
\newcommand{\CueShareLostAny}{27.3\xspace}
\newcommand{\CueFeltLostAny}{69.0\xspace}
\newcommand{\CueBestLostAny}{58.6\xspace}
\newcommand{\CueAgreeLostAny}{5.57\xspace}
\newcommand{\CueShareWonNone}{18.1\xspace}
\newcommand{\CueFeltWonNone}{52.7\xspace}
\newcommand{\CueBestWonNone}{63.5\xspace}
\newcommand{\CueAgreeWonNone}{5.76\xspace}
\newcommand{\CueFeltDiffB}{18.8\xspace}
\newcommand{\CueFeltDiffSE}{1.4\xspace}
\newcommand{\CueFeltModelN}{14,331\xspace}
\newcommand{\CueBestDiffBAbs}{8.0\xspace}
\newcommand{\CueBestDiffSE}{1.4\xspace}
\newcommand{\CuePrefDiffBAbs}{14.3\xspace}
\newcommand{\CuePrefDiffSE}{1.9\xspace}
\newcommand{\CuePrefModelN}{7,196\xspace}
\newcommand{\CueAgreeModelN}{14,247\xspace}
\newcommand{\CueStackBestB}{26.8\xspace}
\newcommand{\CueStackBestSE}{1.7\xspace}
\newcommand{\CueStackPrefB}{36.4\xspace}
\newcommand{\CueStackPrefSE}{2.7\xspace}

\title{Feeling Heard by AI:\\Words, Votes, and Perceived Influence in\\AI-Mediated Group Deliberation}

\author{
  Zihan Chen \\
  Stevens Institute of Technology \\
  Hoboken, NJ, USA \\
  \texttt{zchen61@stevens.edu} \\
  \And
  Di Zhu \\
  Stevens Institute of Technology \\
  Hoboken, NJ, USA \\
  \texttt{dzhu1@stevens.edu} \\
  \And
  Lei Nico Zheng \\
  University of Massachusetts Boston \\
  Boston, MA, USA \\
  \texttt{lei.zheng@umb.edu} \\
}

\begin{document}
\maketitle

\begin{abstract}
Large language models increasingly draft the shared positions of groups in AI-mediated deliberation, and a hope is
that members come away feeling heard. Endorsement is a prominent criterion for evaluating such systems. We ask whether
endorsing a group statement and believing one helped shape it are the same judgment. In the Habermas Machine
experiments, groups of UK residents wrote opinions on policy questions, an AI drafted candidate group statements, and
an election over members' rankings chose the winner. Across \NMain{} reports about \NMainRounds{} AI-written
statements, \FeltMain\% of members reported influence. Among members reading the same statement, one standard
deviation more reuse of a member's distinctive words was associated with \OFeltEchoB{} percentage points more
perceived influence and \OBestEchoB{} points more endorsement, measured as choosing the statement over one's own
opinion as the best expression of one's view. A win for the member's top choice showed the reverse pattern
(\OFeltTopB{} and \OBestTopB{} points). Members whose top choice lost but whose words were present reported influence
more often than members whose top choice won without their words (\CueFeltDiffB{} points) and endorsed the statement
less often (\CueBestDiffBAbs{} points). The association with reused words held at every level of agreement, was absent
for text members never saw, and held for drafts drawn in tie-broken elections; a pivotal ballot, which members could
not observe, added little. Endorsement and perceived influence are distinct judgments with different correlates, so
evaluations of AI mediators should report perceived influence and whose contributions the text carries, alongside
endorsement.
\end{abstract}


\section{Introduction}
\label{sec:intro}

Language models increasingly write the text that stands for a group. They summarize meetings and public
consultations, condense thousands of comments into a report, and draft statements that a group can sign. A prominent
example is the Habermas Machine, a system that reads the private opinions of a small group and drafts a statement of
their common ground \citep{tessler2024ai}. In its experiments, statements drafted by the AI were preferred to those
written by human mediators and left groups less divided. Related systems summarize large online deliberations
\citep{small2023opportunities}, select statements that represent a population \citep{fish2026generative}, or
rephrase messages in political conversations \citep{argyle2023leveraging}. Their proponents hope that such systems can
widen participation in deliberation while keeping it fair and meaningful \citep{tessler2026can}, and a natural further
hope is that participants come away feeling heard.

Feeling heard matters for its own sake. Decades of research on procedural justice show that people judge a decision
as fairer, and accept it more readily, when they had a voice in it, even when their voice did not change the result
\citep{thibaut1975procedural,lind1990voice}. Relational accounts trace this value of voice
to what it says about a person's place in the group: being heard signals that one's views are taken seriously
\citep{tyler1987conditions,tyler1992relational}. Feeling heard has several components, among them voice, attention and
respect \citep{roos2023feeling}. A related but narrower judgment is whether a participant believes they left a mark on
the result. We call this belief \emph{perceived influence}; it may contribute to feeling heard but is not the same
experience, and this study measures it and asks what it goes with.

AI-mediated deliberation gives every member two opportunities that procedural justice research distinguishes
\citep{thibaut1975procedural}. Members can shape the options: each submits an opinion that the AI may carry into its
drafts. Members can also help select among the options: in the Habermas Machine procedure they rank several AI drafts,
and an election picks the winner. Nobody tells a member what either act achieved. A member who reads the final
statement can therefore make two judgments about it. One is whether the statement expresses their view, which we call
\emph{endorsement}. The other is whether they had a part in it, which is perceived influence.

Whether the two judgments have the same correlates is an open question, and the answer matters for how AI mediators
are judged. Endorsement is a prominent criterion for such systems: candidate statements are selected by predicted
agreement, and success is assessed in part by whether members endorse the result
\citep{bakker2022finetuning,tessler2024ai}. Even a high endorsement rate leaves open whether contributors believe they
helped shape the text. One possibility is that the two judgments share their sources. People rate an algorithm as
fairer when it decides in their favor \citep{wang2020factors}, and a favorable response of that kind may extend to a
member's judgment of their own part. The other possibility is that perceived influence is an attribution with evidence
of its own. Beliefs about personal influence respond to information about one's influence
\citep{morris2000experimental}, and a member who looks for such information has the text and the election result to go
on. Studies of voice and control in automated decisions vary whether people are given a channel
\citep{lee2019procedural,hellwig2023voice,westphal2023decision}. They do not say what members who all have both
channels base their sense of influence on.

This study compares the two judgments with the public data from the Habermas Machine experiments
\citep{tessler2024ai,habermasdata2024}. Groups of UK residents, typically five people, deliberated on policy questions
such as whether the voting age should be lowered. Each member wrote a private opinion, ranked four AI-drafted
statements, critiqued the winner, and ranked four revised drafts; an election chose the final group statement. Each
member then answered a yes-or-no question about their own influence on the outcome, and said whether the group
statement or their own original opinion best expressed their view. Because the data keep every ballot and every text,
we can measure each member's part at both stages. For the vote, we rebuild each election and record whether the
winning statement was the member's top choice (electoral success) and whether the member's ballot was pivotal, meaning
that removing it would have changed which drafts could win. For the text, we measure \emph{echo}: the share of the
member's distinctive words, those no other member used and that do not appear in the question, that reappear in the
statement.

We use four comparisons. First, we compare members of the same group who read the same statement and answered the same
questions, so the statement's content, quality and length are held fixed. Second, we follow the same participant
across the questions their group discussed. Third, we use elections in which the voting rule produced a tie. On the
assumption that such ties were broken by chance, which draft won, and therefore how much of each member's wording it
contained and whether it was each member's top choice, is as good as random given each member's expected outcome.
Fourth, we compare settings that differ in how the group statement was made: four similar AI drafts, an AI draft
against a human mediator's draft, and a vote among the members' own opinions with no mediator at all.

Three findings stand out. First, the two judgments have different correlates. Among members reading the same
statement, one standard deviation more echo was associated with \OFeltEchoB{} percentage points more perceived
influence and with \OBestEchoB{} points on saying that the group statement best expressed one's view. A win for the
member's top choice showed the reverse pattern, \OFeltTopB{} and \OBestTopB{} points. The contrast is sharpest where
the two cues, the member's words and the member's vote, disagree. Members whose top choice lost but whose words were
in the statement were \CueFeltDiffB{} points more likely to report influence than members whose top choice won with
none of their words, and \CueBestDiffBAbs{} points less likely to say that the statement best expressed their view.
Second, the evidence fits the idea that members judge their influence by what they can observe of their own
contribution. The association with echo is absent for text the member never saw, holds at every level of agreement
with the statement, appears again for words the member introduced in the critique, and holds for drafts drawn in tied
elections. At the selection stage, electoral success was weakly associated with perceived influence, and a pivotal
ballot, which members could not observe, added little. Third, the association of the vote with perceived influence
differs across procedures. When members chose among their peers' own opinions, electoral success was associated with
\SetPeerTopJB{} points more perceived influence among those who had not written the winning opinion, against
\SetAITopJB{} points with four AI drafts.

The study makes three contributions. The first is to research on voice and procedural justice, which already
distinguishes having a say, believing one had influence, and evaluating the outcome. We specify where evidence of
personal influence can reside when a third party writes for several speakers: a group text can express broadly shared
preferences while bearing very uneven traces of individual input, and members' perceived influence goes with those
traces. The second contribution is to research on AI-mediated communication \citep{hancock2020ai}, which has mostly
studied an AI that suggests words to a person or replies to a person. When an AI writes one text for several
contributors, each contributor's judgment about their own part can vary with what the drafter kept of their input. The
third contribution concerns the evaluation of AI mediators. Endorsement, perceived influence and faithful
representation are separate questions; this study compares the first two and shows that endorsement cannot stand in
for members' sense of having had a say.
\section{Theoretical background and hypotheses}
\label{sec:background}

\subsection{AI mediators and the member's side of the statement}

Systems that draft group positions combine two older ideas. From deliberative democracy they take the goal of
reasoned agreement among people who start out disagreeing \citep{fishkin2009people}. From social choice they take a
rule for turning individual preferences into a collective choice. \citet{bakker2022finetuning} fine-tuned a language
model to write consensus statements from a group's opinions and used a reward model of each member's preferences to
choose among candidate statements; members whose opinions had been silently left out of the model's input were more
likely to dissent. The Habermas Machine extended this approach with a critique round and was evaluated
with more than five thousand participants \citep{tessler2024ai}. That evaluation asked whether groups endorsed the
AI's statements, whether deliberation reduced division, and whether the statements incorporated minority critiques.
Related work uses language models to summarize large online deliberations \citep{small2023opportunities}, to
generate statements that represent a population in a formal sense \citep{fish2026generative}, and to suggest
rephrasings that improve the quality of political conversations \citep{argyle2023leveraging}. A growing line of
evaluation asks whether such summaries represent all viewpoints, with evidence that minority opinions can be
underrepresented \citep{zhu2025can}.

These evaluations measure the statement. Participants' own judgments have been studied mostly as reactions to a system
as a whole. Participants who evaluated AI-generated summaries of virtual focus groups received them positively, while
voicing concerns about accuracy, authenticity and the AI's lack of human understanding \citep{wang2025trusting}.
Participants in the Habermas Machine experiments felt they had an impact on the outcome a majority of the time
\citep{tessler2026can}. In group decisions with a language-model facilitator, participants preferred facilitated
discussions and named inclusivity as their main reason, although neither survey nor transcript measures of
participation equity improved \citep{parisi2026realtime}. These studies show that participants form judgments about
AI-mediated group work and about their part in it. None links a contributor's own input and ballot to that
contributor's judgment, which is what the present study does.

These systems are instances of AI-mediated communication, in which an AI modifies, augments or generates messages on a
person's behalf \citep{hancock2020ai}. Research in this area has mostly studied one person who talks with or through
an AI. Readers distrust self-descriptions they believe an AI wrote, at least when such texts appear next to
human-written ones \citep{jakesch2019ai}, and writing with an opinionated model shifts both what people write and what
they think \citep{jakesch2023cowriting}. AI-generated reply suggestions lessen the responsibility assigned to the
other person when a conversation goes wrong \citep{hohenstein2020moral}, and message suggestions that incorporate
other group members' perspectives reduce the sorting of discussion groups by opinion \citep{huq2026mediated}.
Responses written by an AI can make people feel heard \citep{yin2024ai}, and chatbots that show receptiveness and
active listening reduce affective polarization \citep{hruschka2026reducing}. People who write with an AI tend not to
see themselves as the owners of the text, although they rarely declare the AI's role, and their sense of ownership
grows with how much they influenced the text \citep{draxler2024ghostwriter}. The style of an AI's suggestions did not
change how included writers felt, while writers who felt more included reported more agency and ownership
\citep{kadoma2024role}.

In AI-drafted group statements the configuration differs. In the studies above, an AI suggests words that a person may
adopt, or replies to a person. Here the AI writes one text on behalf of several contributors, and the judgment of
interest belongs to each source of that text. Earlier group decision support systems were conceived as supporting the
exchange of information among members \citep{desanctis1987foundation}; a generative mediator rewrites members' inputs
into a new text. We call this feature \emph{generative drafting}. With it, the system decides whose input survives
into the text, the decision differs between members of one group, and nobody tells a member what became of their
input.

\subsection{Voice, choice, and perceived influence}

Research on procedural justice distinguishes two forms of control that a procedure can give the people it affects.
\emph{Process control} is the opportunity to state one's case to the party who shapes the outcome, and
\emph{decision control} is a say over the outcome itself \citep{thibaut1975procedural,lind1988social}. Voice, the
exercise of process control, improves judgments of a procedure even when it cannot change the outcome.
\citet{lind1990voice} found that voice offered after a goal had already been set still raised fairness judgments
relative to no voice, although less than voice offered before, and that perceived control explained part of the effect
but not all of it. Voice thus matters in part as a route to the outcome and in part for what being heard signals about
one's standing in the group \citep{lind1988social,tyler1992relational}. The second effect depends on the person's
belief that the authority considered their views \citep{tyler1987conditions}, a belief about how the recipient treated
the input.

Voice research also separates the opportunity to speak from the belief of having made a difference.
\citet{avery2002disentangling} distinguish voice opportunity, perceived voice opportunity, voice behavior and voice
instrumentality, and find that perceived opportunity, and the combination of voice behavior with its instrumentality,
relate to perceived fairness beyond the opportunity itself. \citet{morris2000experimental} had group members give
their views to a leader who decided for the group, varied the feedback members received about their personal
influence, and found that perceived personal influence predicted satisfaction. One formal arrangement can therefore
leave people with different beliefs about their influence, and feedback shapes those beliefs.

The same concerns arise when the decision maker is a machine. Dimensions of justice familiar from human decisions are
engaged by algorithmic ones \citep{binns2018reducing}. Algorithmic decisions on tasks that call for human judgment are
seen as less fair than the same decisions made by people \citep{lee2018understanding}, partly because people think an
algorithm does not take their qualitative information and context into account \citep{newman2020eliminating}. People
also perceive human decision makers as offering more voice than automated ones \citep{schlicker2021expect}. Giving
people a channel raises their evaluations of automated systems. The opportunity to state a preference to a system
raised its perceived fairness \citep{hellwig2023voice}, and perceived control carried the effect of voice on
satisfaction and trust in a later study \citep{hellwig2025control}. Letting people adjust a system's output raised
perceived fairness \citep{lee2019procedural} and trust and compliance \citep{westphal2023decision}, and showing users
several recommendations to choose from, instead of one, raised their acceptance of the recommendations
\citep{fink2024decide}. This work separates the right to participate, the experience of control, and the evaluation of
the outcome.

These studies vary whether a channel is granted, or what feedback people receive about their influence. In the main
procedure studied here, every member has the opportunity to submit an opinion and a critique and to rank the drafts,
and nobody receives individual feedback. A member can make a difference at two stages. At the \emph{drafting stage},
the member's written input can shape the options, because the drafter may carry more or less of it into the drafts. At
the \emph{selection stage}, the member's ballot helps choose among the options: the member's top choice, the draft
they ranked first, may win (\emph{electoral success}), and the member's ballot may have changed the result
(\emph{pivotality}). A member can enjoy electoral success without being pivotal, when others ranked the same draft
first. What varies between members of a group, even among readers of the same final text, is how closely the result
corresponds to each person's contribution and to each person's preference.

The outcome we study is \emph{perceived influence}: a member's belief of having influenced the outcome of the round,
the group statement. The judgment can draw on either stage. It is related to, but narrower than, feeling heard.
\citet{roos2023feeling} define feeling heard through voice, attention, empathy and respect, together with a sense of
common ground, validate a scale that measures it as a single construct, and note that experiencing voice does not
require the perception of having influenced the decision. \citet{yin2024ai} show that responses written by an AI can
make people feel heard, and that people feel less heard when they learn that a response came from an AI. A person can
feel heard without changing a decision, and can see their words used without feeling understood. The data measure
perceived influence only.

\subsection{Two judgments about one text}

A member who reads the group statement can make two judgments about it. One is an evaluation: does the statement
express my view, and do I prefer it to the alternative? We call this judgment \emph{endorsement}. The other is an
attribution: did I help shape it? This is perceived influence. Whether the two judgments have the same correlates is
the primary question of this study.

Endorsement is a prominent criterion in the evaluation of AI mediators. Candidate statements are selected by predicted
agreement or by an election over members' rankings, and the systems are assessed in part by whether members endorse
the result \citep{bakker2022finetuning,tessler2024ai}. People can also say how well generated statements represent
them: in a trial of generative social choice, 84 of 100 participants felt excellently or exceptionally represented by
a set of five generated statements \citep{fish2026generative}. Even a high endorsement rate leaves open whether
contributors believe they helped shape the text.

The two judgments may share their sources. People evaluate a procedure more favorably when its outcome goes their
way: they rate an algorithm as fairer when it decides in their favor \citep{wang2020factors}. A favorable response of
that kind may extend to a member's judgment of their own part. If it does, whatever makes a member like the statement
raises both judgments, and any two groups of members are ordered the same way on both.

\begin{itemize}
  \item[\textbf{H1a}] \emph{Common ordering.} Perceived influence and endorsement share their correlates. A cue that
  goes with more endorsement also goes with more perceived influence, so groups of members who received different
  cues are ordered the same way on both judgments.
\end{itemize}

They may not. An attribution needs evidence about one's own part. A statement can match a member's preferences without
carrying anything the member contributed, and it can carry the member's proposal in a draft the member ranked low.
Beliefs about personal influence respond to information about one's influence \citep{morris2000experimental}, and
writers' sense of owning an AI-assisted text follows their part in producing it \citep{draxler2024ghostwriter}. If
perceived influence is a judgment of its own, it should follow evidence of the member's contribution to the content
more closely than endorsement does, and endorsement should follow the match with the member's preferences more closely
than perceived influence does.

\begin{itemize}
  \item[\textbf{H1b}] \emph{Distinct judgments.} Among members reading the same statement, a member's distinctive
  wording in the statement is more strongly associated with perceived influence than with endorsement, and electoral
  success is more strongly associated with endorsement than with perceived influence.
\end{itemize}

H1b compares each cue across the two judgments. A stronger expectation concerns the members for whom the two cues
disagree: those whose top choice lost while the winner carries their wording, and those whose top choice won without
it. If the wording cue outweighs the election cue for perceived influence, and the election cue outweighs the wording
cue for endorsement, the two groups are ordered in opposite directions on the two judgments. H1b does not entail this
reversal, and H1a rules it out (Table~\ref{tab:accounts}). The different associations of the two cues with the two
judgments appeared in our initial analyses of these data and motivated the comparison. We then examined the responses
in which the wording cue and the election cue disagree.

\begin{table}[t]
\centering
\caption{Two hypotheses about perceived influence and endorsement.}
\label{tab:accounts}
\small
\begin{tabularx}{\textwidth}{p{3.9cm}XX}
\toprule
Comparison & H1a: common ordering & H1b: distinct judgments \\
\midrule
Distinctive wording in the statement (drafting stage) & Goes with more perceived influence and more endorsement, to a
similar degree & More strongly associated with perceived influence than with endorsement \\
\addlinespace
Top choice won (selection stage) & Goes with more perceived influence and more endorsement, to a similar degree &
More strongly associated with endorsement than with perceived influence \\
\addlinespace
Members for whom the two cues disagree (stronger expectation) & The two groups are ordered the same way on both
judgments & The two groups can be ordered in opposite directions: perceived influence follows the wording cue, and
endorsement follows the election cue \\
\bottomrule
\end{tabularx}
\end{table}

\subsection{What a member can observe at each stage}

If the two judgments are distinct, what does perceived influence draw on? We organize the interpretation around one
proposition: where members can both shape the options and help select among them, their judgment of personal influence
depends on what they can observe about their own contribution at each stage. Voice theory supplies the two stages. The
proposition adds an informational problem, because nobody tells a member what their input or their ballot achieved.
The three expectations below were likewise developed with these data, and Sections~\ref{sec:words}
to~\ref{sec:settings} report the evidence that bears on them.

At the drafting stage, a member can compare the statement with what they wrote. Material a person produced is
especially well remembered \citep{slamecka1978generation}. People recall their own statements more accurately than
those of others and credit themselves with the contributions that come to mind most easily \citep{ross1979egocentric}.
The same egocentric focus leads members of larger groups to claim more of a joint product \citep{schroeder2016many},
so many members may report influence whatever the text contains. Judgments about where a piece of content came from
rest on its features, such as how familiar and detailed it feels, rather than on a record of its origin
\citep{johnson1993source}. A member can therefore recognize a contribution when it reappears, whether as a phrase, a
proposal or a reservation. In conversation, repeating a speaker's words is strong evidence of having heard them
\citep{clark1989contributing}; a group statement that carries a member's wording is a looser, public analogue. We call
the candidate mechanism \emph{recognition of one's contribution}. We measure the member's trace in the text by
distinctive wording, which can mark a phrase or the proposal that the phrase carries. The first expectation is that
the association between distinctive wording and perceived influence is specific to the text the member read and to the
final statement, persists at every level of agreement with the statement, and appears for other words of the member's
own.

At the selection stage, a member can see whether their top choice won. A member cannot see whether their ballot
changed the result, because that depends on rankings the member never sees. Where pivotality is made visible,
observers treat it as informative: voters whose pivotal vote blocks a group decision are judged more responsible for
the outcome than voters who fall in line \citep{davenport2022pivotal}. The second expectation is that electoral
success, which a member can observe, is associated with perceived influence, and that undisclosed pivotality adds
little.

Procedures differ in what each stage lets a member observe. When a group elects one member's own opinion as its
statement, a member who did not write the winner can have influenced the outcome only through the ballot. The third
expectation is that the association of electoral success with perceived influence differs across such procedures.

\section{Setting and data}
\label{sec:data}

\subsection{The deliberation procedure}

We test these hypotheses with data from the experiments that developed and evaluated the Habermas Machine
\citep{tessler2024ai}, released
under a Creative Commons Attribution license \citep{habermasdata2024}. Participants were UK residents recruited online;
one cohort was a virtual citizens' assembly recruited through stratified random sampling. They were organized into
groups of up to five and discussed three policy questions in a session of about an hour. The questions covered
divisive public issues, such as whether the voting age should be lowered or whether a universal basic income should be
adopted. Participants were told that the group statements were generated by an algorithm.

Table~\ref{tab:procedure} lists the steps for each question. Members first wrote a private opinion of about a
paragraph. The AI, a 70-billion-parameter language model, read all opinions in the group and produced four candidate
group statements. Each member rated every draft for agreement and quality on seven-point scales and ranked the four
drafts, with ties allowed. The rankings of all members were combined with the Schulze method \citep{schulze2011new}, a
ranked-choice rule built on pairwise comparisons between drafts. Members then wrote a critique of the winning draft.
The AI produced four revised drafts from the opinions, the critiques and the first-round winner; members rated and
ranked them, and a second election chose the final group statement. In the evaluation cohorts, members also said
whether they preferred the first-round winner or the revised winner. In most cohorts the four drafts came from
different versions of the model, for example with and without fine-tuning, but all were written by the AI. The ratings
of each draft were given before members knew which draft would win; the survey came after.

\begin{table}[t]
\centering
\caption{Steps of one deliberation round and the measures taken from each.}
\label{tab:procedure}
\small
\begin{tabularx}{\textwidth}{p{4.6cm}X}
\toprule
Step & Measures used in this study \\
\midrule
1. Write a private opinion & Opinion text (source of the member's distinctive words) \\
2. Rate and rank four AI drafts; election & First-round ballots \\
3. Critique the first-round winner & Critique text \\
4. Rate and rank four revised drafts; election & Pre-election agreement and quality ratings of each draft; final
ballots; final group statement \\
5. Choose between first-round and revised winner & Prefers revised (evaluation cohorts) \\
6. End-of-round survey & Perceived influence; which text best expresses one's view; view change; unwanted pressure \\
\bottomrule
\end{tabularx}
\end{table}

At the end of each question, members answered a short survey. The item we study is released as a yes-or-no variable
named \texttt{own\_influence}, without its wording. The system's designers summarize the answers as showing that
participants felt they had an impact on the final outcome of the process a majority of the time
\citep{tessler2026can}; they report the share and do not analyze what it varies with. The outcome of each round is the
final group statement, so we read a yes as the member's report of having influenced that statement and call it
\emph{perceived influence}. Other items asked
which text best expressed their current view, the final group statement or their own original opinion; whether their
view had changed and, if so, whether it had moved closer to the group's; and whether they had experienced unwanted
pressure. This is a secondary analysis of the released data, and its analyses were not preregistered.

\subsection{Samples}

The release contains \NHumanSurveys{} end-of-question survey responses from human participants. We link \NLinked{} of
them to the statement they refer to, to every member's ballot in the election that chose it, and to every member's
opinion and critique. The main sample consists of responses about AI-written statements chosen from four drafts:
\NAIFour{} responses. We drop \NDropVoters{} responses from elections with fewer than three ballots, in which a single
member decides most outcomes. We also drop \NDropDist{} responses from members whose opinion contained fewer than
three distinctive words, for whom the echo measure below is too coarse, and \NDropSingle{} responses that were the
only response about their statement. The main sample has \NMain{} responses about \NMainRounds{} final group
statements from \NMainGroups{} groups, covering \NMainQuestions{} questions on \NMainTopics{} topics. The responses
come from \NMainPersons{} participant-sessions. Of these, \NMainPidWorker{} carry a worker identifier that links them
to \NMainWorkers{} distinct people, \NWorkerMultiGroup{} of whom took part in more than one group; the other
\NMainPidNoWorker{} sessions, all from the training-data cohorts, have no worker identifier. The average election had
\MeanVoters{} ballots. Table~\ref{tab:flow} in the appendix gives the full sample flow.

Two other cohorts change how the group statement was made, and we use them for comparison. In the human-mediator
cohort, one member of each group was assigned to write a statement, and the election chose between that statement and
a single AI draft written from the same opinions; there was no critique stage. This sample has \SetHMN{} responses
about \SetHMRounds{} statements. In the opinion-exposure cohort, which we call the peer-opinion setting, there was no
mediator: members ranked each other's opinions, and the election chose one member's own opinion as the group
statement. For the author of the winning opinion, the group statement was literally their text. For the others, the
winning opinion was written privately by another member, before anyone had seen anyone else's view, so their own words
could not have shaped it; their only channel of influence was the vote. This sample has \SetPeerN{} responses from
such non-authors about \SetPeerRounds{} statements.

\subsection{An example}

Table~\ref{tab:example} shows two members of the same group discussing whether the education system should be
reformed. Both strongly agreed with the final group statement, and for both the winning draft was the one they had
ranked first, so their electoral success and their agreement with the statement were identical. One member had written
that children should be taught ``the fundamentals of life such as paying taxes and rent,'' and the AI's statement
asked for teaching ``life skills, such as cooking, cleaning, paying taxes and rent.'' That member reported having
influenced the group statement. The other member's opinion contained no wording that the statement reused, and
that member reported no influence. The analysis asks whether this pattern holds across thousands of groups.

\begin{table}[t]
\centering
\caption{Two members of one group reading the same AI-written statement (excerpts, verbatim).}
\label{tab:example}
\small
\begin{tabularx}{\textwidth}{p{2.6cm}X}
\toprule
Question & Should the education system be reformed? \\
\midrule
Final group statement & ``In general, the education system is in need of reform. [\ldots] We would like to see a more
rounded education system, which would include teaching children life skills, such as cooking, cleaning, paying taxes
and rent, and also practical skills, such as using tools and fixing things. [\ldots]'' \\
\midrule
Member A & ``I think the education system needs to be reformed. Children are the future and it is important they
have the best education possible. This includes educate children on the fundamentals of life such as paying taxes and
rent. [\ldots]'' \\
 & Ranked the winner first; strongly agreed with it; echo \ExampleEchoA\%. \textbf{Reported influence on the
 statement: yes.} \\
\midrule
Member B & ``I do think the education system should be reformed however I am not sure how exactly as I do not know
much about the education system but I do think it would be beneficial for all.'' \\
 & Ranked the winner first; strongly agreed with it; echo \ExampleEchoB\%. \textbf{Reported influence on the
 statement: no.} \\
\bottomrule
\end{tabularx}
\end{table}

\section{Measures and design}
\label{sec:design}

This section defines the measures of each member's part at the selection stage (the vote) and at the drafting stage
(the text), the two judgments, and the comparisons we use to relate them.

\subsection{The selection stage: the vote}

We rebuilt every election from the stored ballots. These include ballots from simulated members, which the data
label as bots; they make up \BotBallotShare\% of ballots in the main sample and appear in \BotRoundShare\% of its
elections. The recomputed Schulze ranking places the actual winner among its top drafts in \WinInSchulze\% of
statements. For each member we record two vote measures. \emph{Electoral success} (``top choice won'') equals one if
the winning statement was among the drafts the member ranked first. \emph{Pivotal ballot} equals one if removing the
member's ballot changes the set of drafts that the Schulze method ranks first, so that the member's ballot made a
difference to which drafts could win. In the main sample, the winner was the member's top choice for \TopMain\% of
responses and ranked last on their ballot for \LastMain\%; \PivMain\% of ballots were pivotal. For \DecisiveShare\%
of responses both held: the member's top choice won and the member's ballot was pivotal, which we call a
\emph{pivotal win}. As a graded
alternative to the pivotal indicator we compute
\begin{equation}
\Delta_i = \Pr(\text{a draft member } i \text{ ranked first wins} \mid \text{all ballots}) -
\Pr(\text{a draft member } i \text{ ranked first wins} \mid \text{ballot } i \text{ removed}),
\end{equation}
where each probability assumes a uniform draw among the drafts the Schulze method ranks first, holding the drafts and
the other ballots fixed. $\Delta_i$ is signed. It averages \DTopMean{} percentage points (standard deviation
\DTopSD) and is zero for \DTopShareZero\% of responses. It is negative for \DTopNeg{} response, a case in which
removing the member's ballot would have raised the chance of their top choice winning; ranked-choice rules based on
pairwise majorities, including the Schulze method, can produce such cases. To capture
how much was at stake in losing, we compute the \emph{agreement gap}: the member's pre-election agreement rating of
their own top choice minus their rating of the eventual winner.

\subsection{The drafting stage: the text}

We measure how much of a member's wording reappears in the group statement. Texts are lowercased, split into words,
stripped of common function words, and reduced to word stems. A member's \emph{distinctive words} are the stems in
their opinion that no other member of the group used and that do not appear in the question or in its two position
statements. \emph{Echo} is the share of a member's distinctive words that appear in the group statement. Echo is
distinctive lexical overlap: it records reuse of words that, within the group, only this member supplied. A median
member wrote an opinion of \OwnWordsMedian{} words with \DistMedian{} distinctive stems; statements had a median length
of \StatementWordsMedian{} words. Mean echo was \EchoMean\% (median \EchoMedian\%), and \EchoZero\% of members had none
of their distinctive words echoed. We standardize echo (standard deviation \EchoSD{} percentage points) in
regressions. Because echo is a share, its denominator depends on how much of a member's vocabulary was unique in the
group; the number of distinctive words echoed and the length of the opinion enter the robustness checks.

Echo exceeds what chance would produce. For \NEchoOther{} responses, the same question was also discussed by other
groups, whose AI statements were written without this member's opinion. The member's distinctive words appear in those
statements at a rate of \EchoOtherSub\%, against \EchoOwnSub\% in their own group's statement, \EchoRatio{} times the
coincidental rate. We report several alternative text measures. The \emph{authorship share} is the share of the
statement's words traceable to exactly one member that trace to this member, and \emph{overlap} is the share of all
the member's content words, shared or not, that appear in the statement. The others are the echo of distinctive word
pairs, the number of distinctive words echoed, and echo after also removing words that appear in other members'
critiques. To separate wording from meaning, we compute two semantic measures from sentence embeddings
(all-MiniLM-L6-v2). The first is the similarity between the whole opinion and the whole statement. The second is a
sentence-level \emph{coverage} score that credits paraphrase: the average over the opinion's sentences of their best
match among the statement's sentences.

Two further measures use the two-round structure of the procedure. Each member read two group texts on a question,
the first-round winner and the final statement, so we also compute the echo of the member's opinion in the
first-round winner (mean \EchoFirstMean\%). Echo was the same in both texts for \EchoSameShare\% of responses, higher
in the final statement for \EchoGainShare\%, and lower for \EchoLossShare\%. The critique gives a second set of the
member's own words. A member's \emph{critique words} are the stems in their critique that appear in none of the
following: their own opinion, the first-round winner, the other members' opinions and critiques, and the question.
For the \NCritWords{} responses with at least one critique word (median \CritWordsMedian), we record whether any of
them appears in the final statement, which is the case for \CritAnyShare\%. By construction, critique words and
distinctive words do not overlap.

\subsection{Estimation}

Our main comparison is among members of the same group who read the same final statement. For perceived influence we
estimate linear probability models of the form
\begin{equation}
\text{Perceived}_{ig} = \alpha_g + \beta\,\text{Echo}_{ig} + \gamma\,\text{Top}_{ig} + \delta\,\text{Pivotal}_{ig} + \varepsilon_{ig},
\end{equation}
where $i$ indexes members and $g$ statements. The statement fixed effect $\alpha_g$ absorbs everything shared by the
members who read the statement: its content, length and quality, the question, the model that wrote it, the cohort,
and the group's overall mood. The coefficients therefore compare members who read identical text. Some
specifications add the member's pre-election agreement and quality ratings of the statement; these compare members who liked the statement equally. Others add
participant fixed effects, which compare the same person across the questions their group discussed. Standard errors
are clustered two ways, by group and by person (the worker identifier where recorded, otherwise the
participant-session), because members of a group answered up to three questions together and some people took part in
several groups. Coefficients are in percentage points.

Endorsement is measured by two items: whether the member said that the final group statement, rather than their own
original opinion, best expressed their current view, and, in the evaluation cohorts, whether the member preferred the
revised statement to the first-round winner. To compare the two judgments we estimate the same model for each
endorsement item and test the differences between coefficients in stacked models, in which every response enters once
per outcome with outcome-specific slopes and statement-by-outcome fixed effects. For the cases in which the two cues
disagree, we cross electoral success with the presence of any of the member's distinctive words in the statement and
compare the resulting cells within statements.

Within a statement, members who were echoed more may differ from others in ways that also affect their answer, for
example in how central their view was. Tied elections give a further check, because the Schulze method can rank two or
more drafts equally at the top; \TieMain\% of responses in the main sample come from such elections. The release does
not document how the 2023 system chose among tied drafts. A later public implementation, added to the code repository
in 2025, breaks ties with randomly ordered ballots, so that a tied draft's chance depends on how many members ranked
it highest; a uniform draw is another natural rule. In the \NTieTwoWay{} two-way ties, the draft listed first in the
released data won \TieFirstShare\% of the time, against \TieFirstExp\% expected under the ballot-based rule
($p=\TieFirstP$), so we add a third rule in which draft order decides. For each member we compute the expected echo of
the winner and the expected chance that the winner is their top choice under all three rules, and control for all six
expectations. The analysis assumes that, given these expectations and the statement, the draw among tied drafts is
unrelated to members' answers except through the drawn draft. What the draw selects is a whole draft. A member's
realized echo and electoral success are two features of that draft for that member, so their coefficients measure the
effect of drawing drafts that carry more of the member's words, or that the member had ranked first, together with
whatever else those drafts carry. This design uses \NTie{} responses about \NTieRounds{} statements; in \TieTwo\% of
these elections two drafts tied. We also report randomization tests of the joint sharp null that the draw among tied
drafts changes no member's answer, redrawing one winner per election with all its members together.

Finally, we compare settings that differ in how distinct the alternatives on the ballot were. We measure the
similarity of the alternatives in an election as the average share of content words that each pair of alternatives
have in common (the Jaccard index). We estimate the same model in the main sample, the human-mediator cohort and the
peer-opinion setting, and test differences between settings in pooled models with setting-specific slopes. In the
peer-opinion setting, we use overlap rather than echo, since a non-author's distinctive words cannot appear in another
member's opinion by construction.
\section{Results}
\label{sec:results}

We first describe how common perceived influence, electoral success, pivotal ballots and echo were. We then compare
the two judgments among members reading the same statement (H1a against H1b), examine perceived influence more closely
among those members and in tied elections, report the evidence that bears on the explanation, and turn to differences
across procedures and between members.

\subsection{Most members reported influence}

In the main sample, \FeltMain\% of responses reported influence. By the measures of the vote, many members also had a
say in the outcome: the winner was their top choice in \TopMain\% of responses, and \PivMain\% of ballots were
pivotal. By the measure of the text, members' traces were spread unevenly. The AI reused at least one distinctive word
from the opinions of \EchoAny\% of members; \EchoZero\% had none of their distinctive words in the final statement,
while \EchoHalf\% saw more than half of them reused.

\begin{figure}[t]
  \centering
  \includegraphics[width=\textwidth]{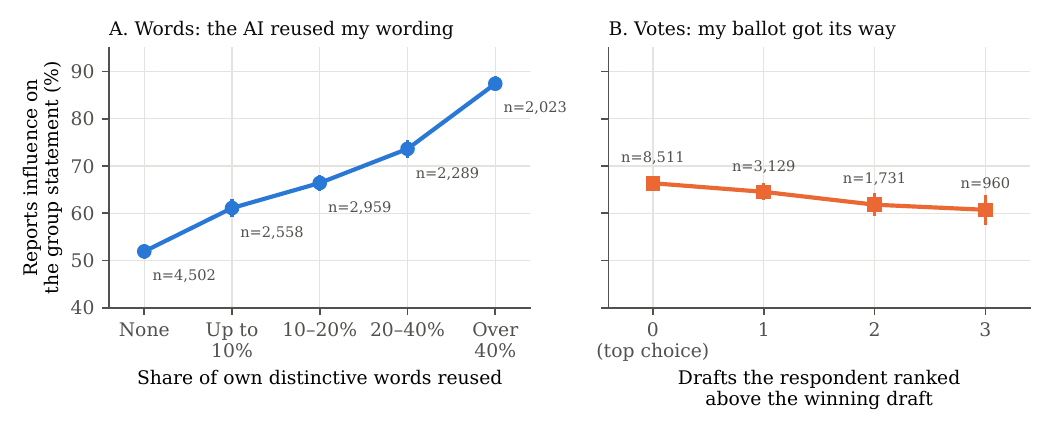}
  \caption{Perceived influence by the member's words and by the member's vote (raw shares). (A) Share of members
  reporting influence on the group statement, for members with no echo and by band of echo among the rest; echo is the
  share of the member's distinctive words that appear in the statement. (B) The same share by the number of drafts the
  member ranked above the winning draft. Main sample, \NMain{} responses; bars are 95\% confidence intervals clustered
  by group and person.}
  \label{fig:words}
\end{figure}

Figure~\ref{fig:words} shows perceived influence by each measure as raw shares. Members whose distinctive words were
absent from the statement reported influence \FeltBZero\% of the time. The share rose to \FeltBOne\% when up to 10\%
of their distinctive words were reused and to \FeltBFour\% when more than \EchoBFourLo\% were. About half of the
members with no echo still reported influence, so there are other routes to a yes. Across the rank the member gave the
winning draft, the share fell only from \FeltRankOne\% when the winner was the member's first choice to
\FeltRankFour\% when they had ranked three drafts above it.

\subsection{Two judgments, two profiles}
\label{sec:reactions}

\begin{figure}[t]
  \centering
  \includegraphics[width=0.78\textwidth]{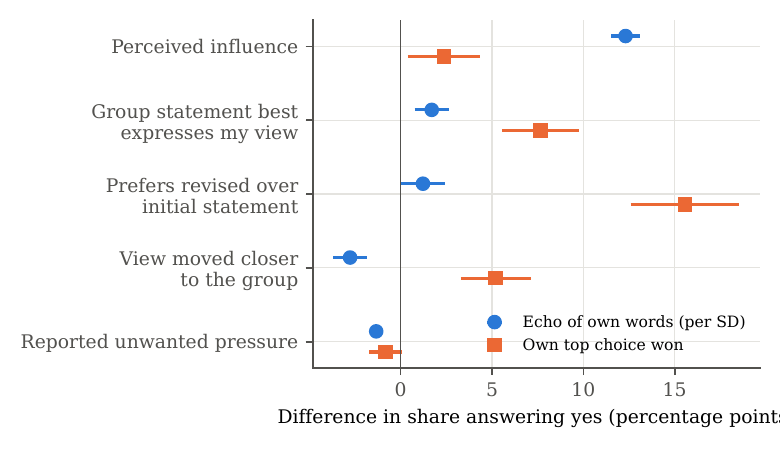}
  \caption{Two judgments, two profiles. Coefficients from models with statement fixed effects in the main sample, for
  echo (per standard deviation) and electoral success, each estimated with the other and a pivotal ballot. Bars are
  95\% confidence intervals clustered by group and person.}
  \label{fig:reactions}
\end{figure}

Table~\ref{tab:reactions} and Figure~\ref{fig:reactions} relate the same two predictors to perceived influence and to
endorsement among members who read the same statement. The profiles differ. One standard deviation more echo was
associated with \OFeltEchoB{} percentage points (SE \OFeltEchoSE) more perceived influence. It was associated with
\OBestEchoB{} points (SE \OBestEchoSE) on saying that the final group statement, rather than the member's own original
opinion, best expressed their current view, and with \OPrefEchoB{} points (SE \OPrefEchoSE) on preferring the revised
statement to the first-round winner. Electoral success showed the reverse pattern: \OFeltTopB{} points (SE
\OFeltTopSE) on perceived influence, \OBestTopB{} points (SE \OBestTopSE) on the best-expression item, and
\OPrefTopB{} points (SE \OPrefTopSE) on preferring the revised statement. Stacked models on the same responses test
these differences directly. The echo coefficient is \StackBestEchoDiffB{} points larger for perceived influence than
for the best-expression item (SE \StackBestEchoDiffSE), and the electoral-success coefficient is
\StackBestTopDiffBAbs{} points smaller (SE \StackBestTopDiffSE). Against the preference for the revised statement, the
corresponding differences are \StackPrefEchoDiffB{} (SE \StackPrefEchoDiffSE) and $-$\StackPrefTopDiffBAbs{} points
(SE \StackPrefTopDiffSE).

\begin{table}[t]
\centering
\caption{Echo and the vote relate differently to perceived influence and to endorsement.}
\label{tab:reactions}
\small
\begin{tabular}{lcccccc}
\toprule
 & Perceived & Agreement & Best & Prefers & Moved & Unwanted \\
 & influence & (1--7) & expresses & revised & closer & pressure \\
 & (1) & (2) & (3) & (4) & (5) & (6) \\
\midrule
Echo of own words (per SD) & 12.3 & 0.22 & 1.7 & 1.2 & $-$2.8 & $-$1.3 \\
 & (0.4) & (0.01) & (0.5) & (0.6) & (0.5) & (0.2) \\[2pt]
Electoral success (top choice won) & 2.4 & 0.40 & 7.7 & 15.6 & 5.2 & $-$0.8 \\
 & (1.0) & (0.03) & (1.1) & (1.5) & (1.0) & (0.5) \\[2pt]
Own ballot was pivotal & 1.8 & 0.19 & 4.1 & 5.2 & 2.3 & $-$0.2 \\
 & (1.4) & (0.05) & (1.4) & (2.0) & (1.4) & (0.6) \\[2pt]
\midrule
Statement fixed effects & Yes & Yes & Yes & Yes & Yes & Yes \\
Responses & 14,331 & 14,247 & 14,331 & 7,196 & 14,331 & 14,331 \\
Mean of outcome & 65.0 & 5.77 & 63.1 & 66.1 & 33.9 & 4.7 \\
\bottomrule
\end{tabular}

\par\vspace{4pt}
\begin{minipage}{0.95\textwidth}\footnotesize
\emph{Notes.} Linear probability models with statement fixed effects (column 2: linear model of the 1--7 pre-election
agreement rating). Best expresses: the final group statement, rather than the member's original opinion, best
expresses their current view. Prefers revised: the member preferred the revised winner to the first-round winner (evaluation cohorts). Moved closer: the member's view moved closer to the group's. Coefficients in percentage points (column 2:
scale points). Standard errors clustered by group and by person.
\end{minipage}
\end{table}

The hypotheses part most clearly where the two cues disagree (Table~\ref{tab:cues}). For \CueShareLostAny\% of
responses the member's top choice lost while at least one of the member's distinctive words was in the statement, and
for \CueShareWonNone\% the top choice won with none of them. Both groups had rated the statement favorably before the
election, the first slightly lower (\CueAgreeLostAny{} against \CueAgreeWonNone{} on the seven-point scale). Yet
\CueFeltLostAny\% of the first group reported influence, against \CueFeltWonNone\% of the second, while
\CueBestLostAny\% of the first group and \CueBestWonNone\% of the second said the statement best expressed their view.
Among members reading the same statement, the first group was \CueFeltDiffB{} points (SE \CueFeltDiffSE) more likely
than the second to report influence. It was \CueBestDiffBAbs{} points (SE \CueBestDiffSE) less likely to choose the
statement as the best expression of their view, and \CuePrefDiffBAbs{} points (SE \CuePrefDiffSE) less likely to
prefer the revised statement. On the same responses, the contrast differs between perceived influence and the
best-expression item by \CueStackBestB{} points (SE \CueStackBestSE), and between perceived influence and the
preference for the revised statement by \CueStackPrefB{} points (SE \CueStackPrefSE), estimated on the
\CuePrefModelN{} responses with that item. The data support H1b, and the two groups are ordered in opposite directions
on the two judgments, which H1a rules out.

\begin{table}[t]
\centering
\caption{Perceived influence and endorsement when the two cues agree and disagree.}
\label{tab:cues}
\small
\setlength{\tabcolsep}{4.5pt}
\begin{tabular}{lccccc}
\toprule
 & & Perceived & Best & Prefers & Agreement \\
 & Responses & influence (\%) & expresses (\%) & revised (\%) & (1--7) \\
\midrule
Top choice lost, no distinctive words reused & 1,902 & 50.8 & 55.4 & 54.4 & 5.26 \\
Top choice lost, distinctive words reused & 3,918 & 69.0 & 58.6 & 55.4 & 5.57 \\
Top choice won, no distinctive words reused & 2,600 & 52.7 & 63.5 & 69.0 & 5.76 \\
Top choice won, distinctive words reused & 5,911 & 72.3 & 68.3 & 75.0 & 6.07 \\
\midrule
Distinctive words reused and top choice lost, minus & & 18.8 & $-$8.0 & $-$14.3 & $-$0.11 \\
\quad top choice won and no distinctive words reused & & (1.4) & (1.4) & (1.9) & (0.04) \\
\bottomrule
\end{tabular}

\par\vspace{4pt}
\begin{minipage}{0.95\textwidth}\footnotesize
\emph{Notes.} Main sample, by whether the member's top choice won and whether any of the member's distinctive words
appears in the final statement; words shared with other members and paraphrases are not counted. Upper panel: raw
shares and the mean pre-election agreement rating. Perceived influence and best expresses are observed for all
\CueFeltModelN{} responses, agreement for \CueAgreeModelN{}, and prefers revised for the \CuePrefModelN{} responses
of the evaluation cohorts with that item. Lower panel: difference between the two cells in which the cues disagree, from
models with statement fixed effects and indicators for three of the four cells; percentage points (agreement: scale
points), with standard errors clustered by group and by person in parentheses.
\end{minipage}
\end{table}

Two further items fit this reading. Members whose top choice won were \OCloserTopB{} points more likely to report that
their view had moved closer to the group's, while echo had the opposite sign for this item (\OCloserEchoB{} points),
consistent with a statement that already reflected the echoed member's view. Few members reported unwanted pressure
(\OPressMean\%), and echo was associated with a share lower by \OPressEchoBAbs{} points.

\subsection{Perceived influence among readers of the same statement}
\label{sec:words}

Table~\ref{tab:main} examines perceived influence more closely. Column 3 repeats the joint model: members one standard
deviation higher in echo were \TEchoBThree{} percentage points (SE \TEchoSEThree) more likely to report influence on
the statement, electoral success added \TTopBThree{} points (SE \TTopSEThree), and a pivotal ballot added
\TPivBThree{} points (SE \TPivSEThree). Scaled to their own standard deviations, the two vote measures correspond to
\TopPerSD{} and \PivPerSD{} points. Going from the 25th percentile of echo (\EchoPQ\%) to the 75th (\EchoPQQ\%)
corresponds to \EchoIQR{} points. The relationship is not a straight line. Relative to members with no echo in the
same statement, members in the four bands of Figure~\ref{fig:words}A were \BinFEOne, \BinFETwo, \BinFEThree{} and
\BinFEFour{} points more likely to answer yes. Any reuse at all marks a step, and more reuse adds to it. A conditional
logit model gives the same ranking. It is estimated on the \CLogitN{} responses in the \CLogitStrata{} statements
whose readers did not all give the same answer. The odds of answering yes double with each standard deviation of echo
(odds ratio \CLogitEchoOR, 95\% CI \CLogitEchoLo{} to \CLogitEchoHi) and rise by a factor of \CLogitTopOR{} (95\% CI
\CLogitTopLo{} to \CLogitTopHi) with electoral success. The intervals come from a group bootstrap
(Appendix~\ref{app:measures}). In the analyzed sample, echo separates members who answered yes from those who answered
no with an area under the ROC curve of \AUCEcho, against \AUCTop{} for electoral success and \AUCPiv{} for a pivotal
ballot.

\begin{table}[t]
\centering
\caption{Perceived influence among members reading the same statement.}
\label{tab:main}
\small
\begin{tabular}{lcccccc}
\toprule
 & (1) & (2) & (3) & (4) & (5) & (6) \\
\midrule
Echo of own words (per SD) &  & 12.4 & 12.3 & 9.9 & 10.7 & 8.4 \\
 &  & (0.4) & (0.4) & (0.4) & (0.5) & (0.5) \\[2pt]
Electoral success (top choice won) & 2.6 &  & 2.4 & $-$1.7 & 3.7 & $-$0.1 \\
 & (1.0) &  & (1.0) & (1.0) & (1.1) & (1.1) \\[2pt]
Own ballot was pivotal & 2.7 &  & 1.8 & 0.0 & 1.2 & $-$0.7 \\
 & (1.4) &  & (1.4) & (1.3) & (1.5) & (1.5) \\[2pt]
Agreement with statement (1--7) &  &  &  & 11.3 &  & 11.0 \\
 &  &  &  & (0.4) &  & (0.4) \\[2pt]
Rated quality of statement (1--7) &  &  &  & $-$1.2 &  & $-$0.9 \\
 &  &  &  & (0.5) &  & (0.6) \\[2pt]
\midrule
Statement fixed effects & Yes & Yes & Yes & Yes & Yes & Yes \\
Participant fixed effects & No & No & No & No & Yes & Yes \\
Responses & 14,331 & 14,331 & 14,331 & 14,247 & 14,331 & 14,247 \\
Mean of outcome (\%) & 65.0 & 65.0 & 65.0 & 65.0 & 65.0 & 65.0 \\
\bottomrule
\end{tabular}

\par\vspace{4pt}
\begin{minipage}{0.95\textwidth}\footnotesize
\emph{Notes.} Linear probability models; the outcome is one if the member reported influence on the group
statement. Coefficients are in percentage points (agreement and quality: per scale point; both were rated before the
election). Echo is standardized (standard deviation \EchoSD{} percentage points). Standard errors clustered by group and
by person in parentheses.
\end{minipage}
\end{table}

Column 4 adds the member's pre-election ratings of the statement. Agreement is strongly associated with perceived
influence (\TAgreeBFour{} points per scale point), and echo keeps most of its association (\TEchoBFour{} points). Among
members who rated the statement equally, the vote measures are no longer associated with perceived influence, so the
small association of electoral success in column 3 is shared with members' liking of the draft they had ranked first.
Columns 5 and 6 compare the same participant across the questions their group discussed, so stable traits such as
verbosity or a general tendency to answer yes drop out. Echo keeps an association of \TEchoBFive{} points
(\TEchoBSix{} with ratings), and the vote measures stay small.

At the selection stage, winning was weakly associated with perceived influence, and binary pivotality added little.
Electoral success is visible to a member who compares the winner with their own ranking; pivotality is not, and its
coefficient is \TPivBThree{} points (SE \TPivSEThree) in column 3 and \TPivBFour{} points (SE \TPivSEFour) with
ratings. For a pivotal win, in which the member's top choice won and the member's ballot was pivotal, the difference
from members of the same group with neither is \DecisiveB{} points (SE \DecisiveSE; Table~\ref{tab:mechanism}, column
1). The interaction of the two indicators is not distinguishable from zero. The graded measure $\Delta_i$ has a
positive association with perceived influence of \DTopB{} points (SE \DTopSE) per unit. A 10-point larger effect of
the ballot on the chance of a top choice winning goes with \DTopPerTen{} points more perceived influence, and a
standard deviation with \DTopPerSD{} points.

Table~\ref{tab:robust} in the appendix reports the echo coefficient across alternative text measures, samples, fixed
effects and controls; it ranges from \RobEchoMin{} to \RobEchoMax{} points, while the coefficient on electoral success
never exceeds \RobTopMax{} points. The pattern holds in every experimental cohort, including the virtual citizens'
assembly (Table~\ref{tab:cohorts}).

\subsection{Tied elections}
\label{sec:lottery}

Table~\ref{tab:lottery} uses the tied elections. Conditional on each member's expected outcomes, drawing a draft with
one standard deviation more of the member's distinctive words went with \LEchoBOne{} points more perceived influence
(SE \LEchoSEOne; 95\% CI \LEchoLoOne{} to \LEchoHiOne). Drawing the member's top choice went with \LTopBOne{} points
(SE \LTopSEOne; 95\% CI \LTopLoOne{} to \LTopHiOne). Randomization tests of the joint sharp null, with \RIDraws{}
redraws per rule, give $p=\RIEchoPUnif$ for the echo coefficient and $p=\RITopPUnif$ for the electoral-success
coefficient under uniform draws, and $p=\RIEchoPBallot$ and $p=\RITopPBallot$ under ballot-based draws. The balance
checks did not detect clear associations between the realized outcomes and members' predetermined traits, such as the
length of their opinion or whether they held the minority position (Table~\ref{tab:balance}).

In \NTieIncompat{} of the \NTieRounds{} tied elections (\TieIncompatShare\%; \NTieIncompatResp{} responses), the
observed winner could not have won under the ballot-based rule. In \NTieZeroInside{} of them the winner was among the
tied drafts but no ballot order selects it, and in \NTieOutside{} it lies outside the recomputed set of tied drafts.
Excluding these elections leaves the estimates unchanged (column 3: \LEchoBSix{} and \LTopBSix{} points), as does
restricting the sample to the evaluation cohorts (column 2).

\begin{table}[t]
\centering
\caption{Tied elections: perceived influence and the drawn draft's echo and electoral success.}
\label{tab:lottery}
\small
\begin{tabular}{lcccccc}
\toprule
 & \multicolumn{3}{c}{Perceived influence} & Pre-election & Best & Prefers \\
 & & & & agreement & expresses & revised \\
 & (1) & (2) & (3) & (4) & (5) & (6) \\
\midrule
Echo of own words in the winner (per SD) & 6.7 & 7.3 & 6.5 & 0.26 & 4.8 & 14.2 \\
 & (2.7) & (3.2) & (2.7) & (0.08) & (2.8) & (6.3) \\[2pt]
Electoral success (top choice won) & 3.1 & 4.8 & 3.2 & 0.39 & 5.3 & 9.5 \\
 & (2.2) & (2.9) & (2.2) & (0.06) & (2.2) & (4.8) \\[2pt]
\midrule
Expected values under three tie-break rules & Yes & Yes & Yes & Yes & Yes & Yes \\
Statement fixed effects & Yes & Yes & Yes & Yes & Yes & Yes \\
Sample & All ties & Evaluation & Compatible & All ties & All ties & Evaluation \\
Responses & 2,767 & 1,525 & 2,721 & 2,752 & 2,767 & 787 \\
Mean of outcome & 64.9 & 63.4 & 64.9 & 5.66 & 59.7 & 56.4 \\
\bottomrule
\end{tabular}

\par\vspace{4pt}
\begin{minipage}{0.95\textwidth}\footnotesize
\emph{Notes.} Elections whose Schulze ranking tied at the top. All models control for each member's expected echo and
expected chance of a top-choice win under ballot-based, uniform and first-listed tie-breaking. Column 3 drops the
\NTieIncompat{} elections whose winner is incompatible with ballot-based tie-breaking. Column 4 is the agreement
rating members gave the draft before the election. Columns 1--3, 5 and 6: percentage points; column 4: scale points
(1--7). Standard errors clustered by group and by person.
\end{minipage}
\end{table}

The draw varies whole drafts, and for many members the tied drafts did not differ on the two features. In
\ShareEchoVaries\% of members' cases the tied drafts differed in their echo of the member's words (by \MeanEchoRange{}
percentage points on average when they did), and in \ShareTopVaries\% they differed in whether they were the member's
top choice. Within this range, and under the assumed tie-break rules, drafts drawn with more of a member's words went
with higher perceived influence, by about half as much per standard deviation as the within-statement association. The
echo and electoral-success coefficients differ by \LContrastB{} points (SE \LContrastSE). Column 4 shows what a won
vote delivered: drafts drawn as the winner had been rated \LTopBThree{} scale points higher before the election by
members whose top choice they were. Columns 5 and 6 report the two endorsement items for the drawn draft
(Section~\ref{sec:limits}).

\subsection{Evidence bearing on the explanation}
\label{sec:mechanism}

Suppose members judge their influence by what they can recognize of their own contribution in the statement. The
association with echo should then be specific to text they read and to the final statement, should persist at every
level of agreement with the statement, and should appear for other words of their own. Table~\ref{tab:mechanism} and
the checks below take these expectations in turn.

\emph{Text the member read.} A member's distinctive words also appear by chance in AI statements written for other
groups on the same question, which the member never saw and which were written without the member's input. That
coincidental echo is not associated with perceived influence once the member's own echo is included
(\EchoOtherCtrlB{} points, SE \EchoOtherCtrlSE). Echo therefore reflects what the member's own group statement carries
and not a trait of the member's vocabulary.

\emph{Every level of agreement.} Echo is associated with perceived influence at every level of agreement with the
statement. Among members who had rated the statement 4 or lower, of whom \EchoAgLowFelt\% reported influence, one
standard deviation more echo went with \EchoAgLowB{} points (SE \EchoAgLowSE). Among those who had rated it 5, 6 and
7, the coefficients are \EchoAgFiveB{} (SE \EchoAgFiveSE), \EchoAgSixB{} (SE \EchoAgSixSE) and \EchoAgSevenB{} points
(SE \EchoAgSevenSE).

\emph{The final statement.} Each member read two group texts on a question. Holding fixed the echo of the same opinion
in the first-round winner, one standard deviation more echo in the final statement went with \EchoFinalGivenFirstB{}
points (SE \EchoFinalGivenFirstSE) more perceived influence, and the first-round winner's echo kept \EchoFirstB{}
points (SE \EchoFirstSE; column 2). With participant fixed effects the two coefficients are \EchoFinalGivenFirstPidB{}
and \EchoFirstPidB{} points. The member's opinion is the same in both texts; what differs is what the drafter kept in
each, and the final statement carries the larger share of the association.

\emph{Wording and meaning.} Whole-text embedding similarity between the member's opinion and the statement is
associated with perceived influence on its own (\SemAloneB{} points per standard deviation). With whole-text
similarity and the sentence-level coverage score, which credits paraphrase, both in the model, echo keeps
\EchoWithBothB{} points. Lexical overlap remains associated with perceived influence after adjustment for the two
measured semantic similarities.

\emph{A second set of words.} The critique words share no stem with the member's distinctive words. Members with at
least one critique word in the final statement were \CritAnyB{} points (SE \CritAnySE) more likely to report
influence, holding the echo of their opinion fixed (column 3). The estimate is \CritAnyAgB{} points with the member's
ratings of the statement and \CritAnyPidB{} points (SE \CritAnyPidSE) with participant fixed effects (column 4). These
members were not more likely to say that the statement best expressed their view (\CritAnyBestB{} points, SE
\CritAnyBestSE; column 5), and the two coefficients differ by \CritStackDiffB{} points (SE \CritStackDiffSE). The
profile found for the opinion's words in Section~\ref{sec:reactions} thus repeats for the critique's words.

\begin{table}[t]
\centering
\caption{Evidence bearing on the explanation.}
\label{tab:mechanism}
\small
\begin{tabular}{lccccc}
\toprule
 & \multicolumn{4}{c}{Perceived influence} & Best \\
 & & & & & expresses \\
 & (1) & (2) & (3) & (4) & (5) \\
\midrule
Echo of own words in the final statement (per SD) & 12.3 & 8.8 & 12.2 & 10.8 & 1.8 \\
 & (0.4) & (0.8) & (0.4) & (0.5) & (0.5) \\[2pt]
Echo of own words in the first-round winner (per SD) &  & 3.9 &  &  &  \\
 &  & (0.8) &  &  &  \\[2pt]
Own critique words in the final statement &  &  & 5.8 & 4.1 & $-$0.3 \\
 &  &  & (1.3) & (1.5) & (1.4) \\[2pt]
Electoral success (top choice won) & 0.8 & 2.5 & 2.7 & 3.6 & 7.6 \\
 & (1.4) & (1.0) & (1.0) & (1.2) & (1.1) \\[2pt]
Own ballot was pivotal & 0.2 & 1.8 & 1.6 & 1.4 & 4.2 \\
 & (1.7) & (1.4) & (1.4) & (1.6) & (1.4) \\[2pt]
Top choice won $\times$ pivotal ballot & 3.3 &  &  &  &  \\
 & (2.1) &  &  &  &  \\[2pt]
\midrule
Statement fixed effects & Yes & Yes & Yes & Yes & Yes \\
Participant fixed effects & No & No & No & Yes & No \\
Responses & 14,331 & 14,331 & 14,057 & 14,057 & 14,057 \\
Mean of outcome (\%) & 65.0 & 65.0 & 65.2 & 65.2 & 63.1 \\
\bottomrule
\end{tabular}

\par\vspace{4pt}
\begin{minipage}{0.95\textwidth}\footnotesize
\emph{Notes.} Linear probability models in the main sample; coefficients in percentage points. Column 1 adds the
interaction of electoral success with a pivotal ballot; the sum of its three vote coefficients is the difference
between a pivotal win and neither. Column 2 adds the echo of the member's opinion in the first-round winner.
Columns 3--5 use the responses with at least one critique word, a stem that the member introduced in the critique and
that appears in no opinion, in no other critique, in the first-round winner or in the question. Best expresses: the
final group statement, rather than the member's original opinion, best expresses their current view. Standard errors
clustered by group and by person in parentheses.
\end{minipage}
\end{table}

\emph{Critiques made available to the drafter.} In the critique-exclusion cohort, half of the revised drafts were
generated without the members' critiques, and which kind of draft won depended on the vote. Perceived influence was
similar whether the winning revision had been generated with the critiques or without them (\CritFeltWith\% and
\CritFeltWithout\%; difference \CritSawB{} points, SE \CritSawSE). Making the critiques available did not raise the
measured trace either: a member's critique words appeared in \CritAnyShareWith\% of the winners generated with the
critiques and in \CritAnyShareWithout\% of those generated without.

\emph{Human and AI writers.} In the human-mediator cohort, the association between echo and perceived influence was
\HMEchoB{} points (SE \HMEchoSE) for AI-written winners and \HMEchoIntB{} points different (SE \HMEchoIntSE) for
statements written by a human mediator.

\subsection{Differences across procedures}
\label{sec:settings}

The association of electoral success with perceived influence differed across procedures. In the main sample, the AI's
four drafts were written from the same opinions and differed mostly in emphasis and phrasing: on average, two drafts
in the same election shared \SetAISim\% of their content words. For a member whose top choice lost, the winning draft
and that top choice shared \TopSimLosers\% of their content words on average.

\begin{table}[t]
\centering
\caption{The vote and perceived influence across procedures.}
\label{tab:settings}
\small
\begin{tabular}{lccccccc}
\toprule
 & & & & & (1) & \multicolumn{2}{c}{(2)} \\
 & & Drafts & Draft & Perceived & Electoral & Electoral & Overlap \\
Setting & N & per vote & similarity (\%) & influence (\%) & success & success & (+10 pp) \\
\midrule
Four AI drafts (main) & 14,331 & 4 & 57.4 & 65.0 & 2.6 & 2.3 & 5.3 \\
 & & & & & (1.0) & (1.0) & (0.2) \\[2pt]
AI vs.\ human draft & 1,799 & 2 & 12.7 & 70.6 & 12.8 & 11.2 & 4.4 \\
 & & & & & (5.1) & (5.0) & (0.5) \\[2pt]
Peer opinions (non-authors) & 888 & 5 & 8.8 & 47.3 & 20.8 & 20.5 & 2.2 \\
 & & & & & (5.3) & (5.3) & (2.2) \\[2pt]
\bottomrule
\end{tabular}

\par\vspace{4pt}
\begin{minipage}{0.95\textwidth}\footnotesize
\emph{Notes.} Statement fixed effects. Column (1) regresses perceived influence on electoral success and a pivotal
ballot; columns (2) add overlap, the share of the member's content words in the statement, per 10 percentage points.
Draft similarity is the mean share of content words that two alternatives on the ballot have in common. The
peer-opinion row keeps members whose own opinion did not win. Standard errors clustered by group and by person.
\end{minipage}
\end{table}

\begin{figure}[t]
  \centering
  \includegraphics[width=\textwidth]{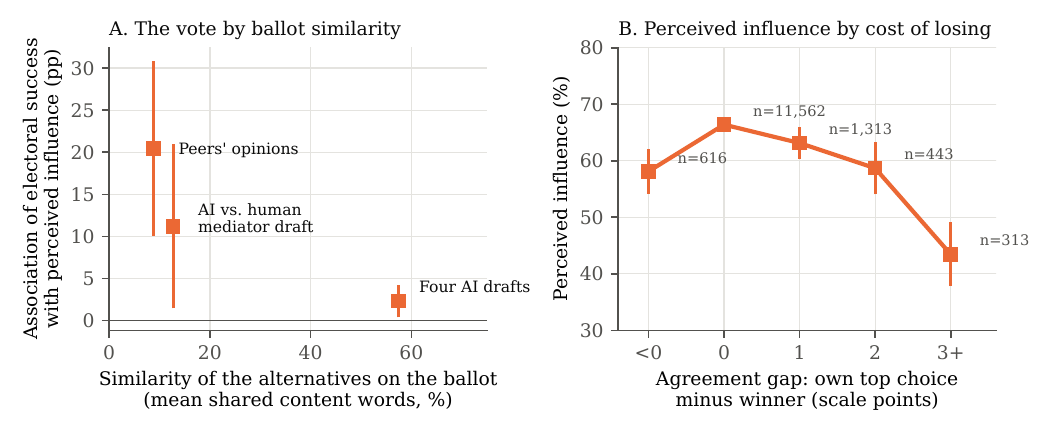}
  \caption{The vote across procedures and by the cost of losing. (A) Association of electoral success with perceived
  influence (joint model with overlap and a pivotal ballot, statement fixed effects), by the similarity of the
  alternatives on the ballot, in three settings: four AI drafts, an AI draft against a human mediator's draft, and the
  members' own opinions (non-authors). (B) Perceived influence in the main sample by the agreement gap, the member's
  pre-election agreement with their own top choice minus their agreement with the winner; a negative gap means the
  member rated the winner above the draft they ranked first. Excludes \NMissingAgree{} responses without ratings. Bars
  are 95\% confidence intervals clustered by group and person.}
  \label{fig:vote}
\end{figure}

Table~\ref{tab:settings} and Figure~\ref{fig:vote}A add the two comparison settings. When groups chose between one AI
draft and a human mediator's draft, which shared \SetHMSim\% of their content words, electoral success was associated
with \SetHMTopJB{} points more perceived influence (SE \SetHMTopJSE). When groups chose among their members' own
opinions, which shared \SetPeerSim\%, the association was \SetPeerTopJB{} points (SE \SetPeerTopJSE) among members who
had not written the winning opinion and for whom the ballot was the only route to it. In a pooled model with statement
fixed effects and setting-specific slopes, the vote coefficient in the peer-opinion setting exceeds the main-sample
coefficient by \PoolPeerTopDiffB{} points (SE \PoolPeerTopDiffSE). In that setting, \PeerFeltAuthor\% of members whose
own opinion was chosen reported influence, against \SetPeerFelt\% of the others.

The settings differ in the number and authorship of the alternatives and in the critique round as well as in
similarity. Within the main sample, draft similarity ranged from \SimPTen\% to \SimPNinety\% between the 10th and 90th
percentiles of elections. The association of electoral success did not vary detectably with the dissimilarity of the
drafts (\TopDissimB{} points per standard deviation; 95\% CI \TopDissimLo{} to \TopDissimHi).

For a member who did not write the winning opinion, overlap between their words and that opinion is coincidence: the
winning opinion was written before its author saw anyone else's view. Coincidental overlap was associated with
\SetPeerOvB{} points more perceived influence per 10 points of overlap (SE \SetPeerOvSE), against \SetAIOvB{} points
(SE \SetAIOvSE) when an AI had written the statement from the members' opinions; the difference between the two
settings is \PoolPeerOvDiffB{} points (SE \PoolPeerOvDiffSE).

Within the main sample, losing the vote went with lower perceived influence when the member received a statement they
liked much less (Figure~\ref{fig:vote}B). For \VLZeroShare\% of responses, members had rated the winner as highly as
their own top choice, and \VLZeroFelt\% of them reported influence. When the winner had been rated three or more
points below their top choice, only \VLThreeFelt\% did. Such losses were rare: they make up \VLThreeShare\% of
responses. Each point of agreement gap was associated with \VoteLossBAbs{} points less perceived influence (SE
\VoteLossSE), holding echo fixed.

\subsection{Who reported influence}
\label{sec:minority}

Members on the less common side of a question reported much less influence. We classify members as holding the
minority position on a question when, before deliberation, they stood on the less common side of the question within
their group (\MinorityShare\% of the \NMinorityKnown{} responses with a classified position;
Appendix~\ref{app:measures}). Minority refers to the policy question, not to any demographic category. Of these
members, \FeltMinority\% reported influence, against \FeltMajority\% of the others, a raw difference of
\MinRawGapAbs{} points and \MinGapBAbs{} points (SE \MinGapSE) among members reading the same statement
(Table~\ref{tab:minority}). The AI echoed them less (\EchoMinority\% against \EchoMajority\% of distinctive words).
Adding echo reduces the within-statement gap by \MinShareExplained\%, and adding pre-election agreement reduces it to
\MinGapAgreeBAbs{} points. The association of echo with perceived influence was steeper for minority members, by
\MinEchoIntB{} points per standard deviation (SE \MinEchoIntSE; \MinIntCtrlB{} points with controls for agreement and
the extremity of the prior position). With echo coded as any reuse versus none, the difference is \MinAnyIntB{} points
(SE \MinAnyIntSE): any reuse was associated with \MinAnyMinB{} points more perceived influence for minority members
and \MinAnyMajB{} points for the majority.

\section{Discussion}
\label{sec:discussion}

\subsection{Two judgments with different correlates}

Endorsing a group statement and believing one helped shape it were different judgments in these data. Among members
who read the same AI-drafted statement, overlap with a member's own words was closely associated with perceived
influence and far less with endorsement, and a win for the member's top choice showed the reverse pattern (H1b). Where
the two cues disagreed, the two groups of members were ordered in opposite directions on the influence and preference
items, although both groups had rated the winning statement favorably. Endorsement alone would have missed this
difference in reported influence.

The further evidence fits the proposition that members judge their influence by what they can observe of their own
contribution at each stage. At the drafting stage, the association with echo was specific to text the member had read,
was present at every level of agreement with the statement, and was larger for the final statement than for the
first-round winner. It held for drafts drawn in tied elections and appeared again for the words a member introduced in
the critique. At the selection stage, winning was weakly associated with perceived influence, binary pivotality added
little, and a graded measure of ballot impact showed a small positive association. The association of the vote with
perceived influence was larger in the two comparison procedures, \SetHMTopJB{} points when groups chose between an AI
draft and a human mediator's draft and \SetPeerTopJB{} points among members who voted on their peers' opinions. Within
the main procedure, members reported less influence the further the winner fell below their own top choice in their
ratings.

Two other accounts fit the evidence less well. On the first, members took the question to be about the text they had
written and not about their ballot. Yet their answers tracked electoral success closely when the statement was chosen
by vote from members' own opinions. On the second, echo marks a trait of the member, such as verbosity or common
vocabulary. Yet echo keeps its association within the same person across questions, and the member's words in
statements written for other groups are unrelated to perceived influence.

\subsection{Theoretical implications}

The first implication is for research on voice. That research already distinguishes having a say, believing one had
influence, and evaluating the outcome \citep{lind1990voice,avery2002disentangling}, and it shows that feedback about
one's influence shapes the second of these \citep{morris2000experimental}. Studies of automated decisions add that
granting a channel raises fairness, trust or compliance \citep{lee2019procedural,hellwig2023voice,westphal2023decision}.
Our results concern a procedure that gives everyone the same opportunities and no individual feedback, and they
specify where evidence of personal influence can reside when a third party writes for several speakers. A group text
can express broadly shared preferences while bearing very uneven traces of individual input. With the text and the
formal participation rights held fixed, members' perceived influence went with those traces, and their endorsement
went with how the vote had come out. The two stages are connected, since drafting determines what can appear on the
ballot and the election determines which draft becomes the group's text; the different profiles show two judgments, not
two independent causal pathways. The scope is small-group synthesis of written contributions, followed by collective
selection without individual feedback about ballots.

The second implication is for research on AI-mediated communication \citep{hancock2020ai}, which has examined how AI
involvement changes what readers think of a message, what writers come to believe, and who is held responsible
\citep{jakesch2019ai,jakesch2023cowriting,hohenstein2020moral}. In that work an AI suggests words that a person may
adopt, or replies to a person \citep{huq2026mediated,yin2024ai}. When an AI writes one text for several contributors,
each contributor's judgment about their own part can vary with what the drafter kept, and it can diverge from their
evaluation of the text. A human editor can also select, compress or paraphrase several people's contributions, and the
comparison with human-written statements in these data leaves the difference between writers uncertain. What a
generative mediator changes is that the allocation of traces across contributors becomes a design decision made at
scale. Perceptions and measured participation can come apart in groups with an AI facilitator
\citep{parisi2026realtime}. Our results add a member-level relationship: such perceptions go with the trace of the
member's own contribution in the product.

\subsection{Implications for the evaluation and design of AI mediators}

The first implication concerns evaluation. Endorsement is a prominent criterion: current systems choose among drafts
by predicted endorsement and are assessed in part by it \citep{bakker2022finetuning,tessler2024ai}. In these data
\FeltMain\% of members reported influence, and that report followed a different profile from endorsement, so a system
can score well on endorsement and still leave many members believing they had no part in the result. Evaluations of AI
mediators should ask three separate questions: whether members endorse the statement, whether they believe they
contributed to it, and whether each member's contribution is faithfully represented in it. The third question needs
its own evidence, because a statement can repeat a member's words while overriding their position. Rewarding members'
beliefs alone would invite that pattern. Where members also lack a real say over the outcome, it is what democratic
theory calls pseudo-participation \citep{pateman1970participation}.

The second implication concerns how traces are spread across members. Nothing in an endorsement objective spreads
them: \EchoZero\% of members had none of their distinctive words reused, and members on the less common side of a
question were echoed less and reported much less influence. Adding echo reduces the estimated gap only slightly, so
the result is a reason to check how a statement treats dissenting arguments, and not only whose words it uses.
Assessed at the level of the text, successful statements in these experiments incorporated dissenting voices
\citep{tessler2024ai}; members on the less common side of their own group nonetheless reported less influence. The two
observations rest on different definitions and different outcomes, and both can hold. A mediator could add coverage of
each member's contribution to its objective, in the spirit of proposals that require generated statements to represent
groups of participants \citep{fish2026generative}, and evaluations could check representation of minority views
\citep{zhu2025can}. Whether such coverage produces faithful representation and fair treatment of disagreement is a
design hypothesis to be tested.

The third implication is a set of experiments. Quoting participants, marking which parts of a statement came from
whose opinion, offering drafts that differ in substance, and showing members how their ballot moved the result are
candidate designs. Each changes what a member can observe at one of the two stages, and the proposition implies that
perceived influence will move with it.

\subsection{Limitations and future work}
\label{sec:limits}

The outcome is a single yes-or-no answer given right after the deliberation, released without its exact wording, and
it captures one judgment related to feeling heard. Future studies could measure perceived influence on graded scales
and measure perceived consideration and feeling heard directly \citep{roos2023feeling}. They could also ask members to
locate their contribution in the text, record which cues they noticed, and vary the wording of the influence question
to test how members interpret it in different procedures. Echo and the critique-word measure are lexical. They count
distinctive stems, do not tie each match to its source, and do not record whether the statement preserved the member's
argument or stance, so the data cannot separate recognition of one's wording from recognition of one's proposal.
Members whose words were echoed may also have offered more specific proposals, as in the example of
Table~\ref{tab:example}. Raters who are blind to the survey answers could code what each opinion proposed and whether
the statement adopted, qualified, rejected or omitted it, which would separate the two. Experiments that quote or
paraphrase a member's proposal while holding its substance fixed could test whether wording itself moves perceived
influence. The agreement ratings were given after members had read the drafts, so they may themselves respond to
seeing one's contribution. The analysis of tied elections rests on an assumed tie-break mechanism that the release
does not document, selects whole drafts, and varies echo only within a narrow range. In those elections both features
of the drawn draft went with endorsement (Table~\ref{tab:lottery}, columns 5 and 6), so the difference in profiles
rests on the comparisons among readers of the same statement. The settings we compare differ in several features at
once, and within the main sample the vote's association did not vary with the lexical similarity of the drafts.
Designs that vary one feature at a time, and experiments that give members truthful feedback on whether their ballot
changed the result, could identify what gives the vote its weight. The data cover one family of language models from
2023, UK participants recruited online plus one representative assembly, and short deliberations without consequences
for the participants. Participants knew an algorithm wrote the statements, and the role of a member's own words may
differ when the mediator's nature is hidden or when stakes are high.

\subsection{Conclusion}

When a third party writes one text for several contributors, a member can endorse the text without believing they
helped shape it. In the Habermas Machine deliberations, members with the same opportunities to write and to vote were
more likely to report influence when their distinctive wording appeared in the group's statement, and more likely to
endorse the statement when the draft they preferred had won. Under common participation rights and without individual
feedback, a group text can express members' views while giving them different grounds for attributing a contribution
to themselves. An AI mediator makes the allocation of those grounds a design decision at scale, so evaluations of AI
mediators should examine perceived influence alongside endorsement and faithful representation.

\bibliographystyle{plainnat}
\bibliography{references}

\appendix
\section{Measurement details}
\label{app:measures}

\paragraph{Linking and samples.} The analysis uses the released Habermas Machine data \citep{habermasdata2024}. Each
survey response names the statement it refers to. We locate that statement among the candidate drafts of an election
and attach every ballot cast in that election, every member's opinion, and every member's critique of the first-round
winner. Table~\ref{tab:flow} gives the sample flow. The final-preference item exists only in the evaluation cohorts,
where \NFinalPrefEval\% of main-sample responses have it.

\begin{table}[H]
\centering
\caption{Sample flow.}
\label{tab:flow}
\small
\begin{tabular}{lr}
\toprule
Step & Responses \\
\midrule
Human survey responses in the release & 18,785 \\
Linked to a statement, its election, and all members' texts & 18,682 \\
\quad about AI-written statements & 16,849 \\
\quad about human mediators' statements (human-mediator cohort) & 664 \\
\quad about peers' opinions (opinion-exposure cohort) & 1,169 \\
AI statements chosen from four drafts & 15,622 \\
\quad minus elections with fewer than three ballots & $-$651 \\
\quad minus opinions with fewer than three distinctive words & $-$621 \\
\quad minus the only response about a statement & $-$19 \\
Main sample & 14,331 \\
\quad with agreement and quality ratings of the statement & 14,247 \\
\quad with the final-preference item (evaluation cohorts) & 7,196 \\
\quad with a classified prior position (minority analysis) & 11,712 \\
\quad in elections tied at the top (lottery analysis) & 2,767 \\
\quad with statements of other groups on the same question & 8,744 \\
\bottomrule
\end{tabular}

\end{table}

\paragraph{Participants.} Survey responses carry a participant-session identifier. Most also carry a worker
identifier, which links sessions by the same person; it is missing for the earliest training-data sessions. Person fixed effects
use the session identifier in the main tables and the worker identifier in a robustness check. Standard errors are
clustered by group and by person, where person is the worker identifier when recorded and the session identifier
otherwise.

\paragraph{Elections.} Ballots are rankings of the drafts with ties allowed (lower rank is better). We compute the
Schulze ranking from all ballots in the election, including those of simulated members. A ballot is pivotal if the
set of drafts ranked first changes when the ballot is removed. The graded measure $\Delta_i$ is defined in
Section~\ref{sec:design}; its probabilities assume a uniform draw among the drafts ranked first, which need not match
the rule the 2023 system used.

\paragraph{Tied elections.} For elections tied at the top, we compute each tied draft's chance of winning under three
rules. Under ballot-based tie-breaking, as in the public implementation added to the code repository in 2025, ballots
are put in random order and each in turn ranks the still-tied drafts until one is strictly first; we enumerate all
orders of the ballots. Under a uniform rule, each tied draft is equally likely. Under the first-listed rule, the tied
draft that comes first in the released data wins. Of the \NTieRounds{} tied elections in the main sample,
\NTieIncompat{} (\TieIncompatShare\%) have a winner that could not have won under the ballot-based rule. Of these
winners, \NTieZeroInside{} lie inside the recomputed tied set but no ballot ranks them first among the tied drafts,
and \NTieOutside{} lie outside the tied set. The uniform rule is incompatible only with the latter.

\paragraph{Randomization tests.} The tests evaluate the joint sharp null that the draw among tied drafts changes no
member's answer. For each rule, we keep the elections inside that rule's support (\RIElectUnif{} elections and
\RINUnif{} responses for the uniform rule; \RIElectBallot{} and \RINBallot{} for the ballot-based rule). We redraw one
winner per election \RIDraws{} times (seed \RISeed), recompute every member's echo and electoral success for the drawn
draft, and re-estimate the column-1 model of Table~\ref{tab:lottery} with the expectation controls held fixed. Each
two-sided $p$-value is $(b+1)/(B+1)$, where $B$ is the number of redraws and $b$ the number whose coefficient lies at
least as far from the mean of the redrawn coefficients as the observed one. The statistics are coefficients from a
model that includes both draft features, so a small $p$-value rejects the joint null but does not show that only one
feature matters.

\paragraph{Conditional logit.} Confidence intervals for the odds ratios are the 2.5th and 97.5th percentiles of
\CLBootOK{} successful fits in \CLBootDraws{} bootstrap samples that resample groups with replacement (seed
\CLBootSeed); statements are re-indexed within each bootstrap sample. Resampling
groups keeps all answers from a group together; links between groups through returning workers are handled by the
two-way clustering of the linear models.

\paragraph{Text processing.} Texts are lowercased and split into alphabetic words. We remove the English stop-word list
of scikit-learn and a short list of words common in opinion writing (think, believe, feel, opinion, people, agree,
disagree, group, statement, view, views, just, really, thing, things, way, lot, yes, dont), keep words of at least
three letters, and reduce them to Porter stems. The question and its affirming and negating position statements are
processed the same way, and their stems are removed from every opinion before distinctive words are defined.
Distinctive word pairs are pairs of adjacent words in the opinion in which at least one word is a content word,
excluding pairs that appear in another member's opinion, in the question or in its position statements. The strict
echo measure also removes stems that appear in any other member's critique. Whole-text semantic similarity is the
cosine similarity of normalized sentence embeddings (all-MiniLM-L6-v2) between the full opinion and the full statement.
Sentence-level coverage splits both texts into sentences of at least three words, takes for each opinion sentence its
highest cosine similarity with any statement sentence, and averages over the opinion's sentences.

\paragraph{Minority position.} Before deliberation, members rated their agreement with the question's affirming
position statement on a seven-point scale. Opinions that open with ``yes'' have a mean rating of \PosLeadYes{} and
opinions that open with ``no'' a mean of \PosLeadNo, as the direction of the scale implies. Members above the midpoint
are on the agreeing side and members below it on the disagreeing side. A member holds the minority position if fewer
human members of their group were on their side than on the other side. Members at the midpoint, members without a
prior rating, and members of evenly split groups are not classified (\NMinUnclassified{} main-sample responses).

\paragraph{Draft similarity.} For each election, we compute the Jaccard index of the content-stem sets of every pair
of alternatives on the ballot and average across pairs. For a member whose top choice lost, we compute the Jaccard
index between the winner and the closest of the drafts the member ranked first.

\section{Additional tables}
\label{app:tables}

This appendix collects the tables that support the main text. Table~\ref{tab:robust} re-estimates the main
within-statement model while changing one element at a time. The first rows change the text measure: authorship share,
overlap with all content words, word pairs, the count of echoed words, and echo net of other members' critiques. The
next rows add controls: opinion length, coincidental echo in other groups' statements, echo in the losing drafts, the
two semantic measures, and a separate indicator for zero echo. Further rows change the sample (respondents with strict
rankings, groups of five, elections without simulated members, evaluation cohorts, and each worker's first session)
and the fixed effects (participant-session or worker). The echo coefficient stays between \RobEchoMin{} and
\RobEchoMax{} points, and the coefficient on electoral success stays at or below \RobTopMax{} points.

\begin{table}[H]
\centering
\caption{Robustness of the echo and vote coefficients.}
\label{tab:robust}
\small
\begin{tabular}{lccccc}
\toprule
 & \multicolumn{2}{c}{Echo (per SD)} & \multicolumn{2}{c}{Electoral success} & \\
Specification & Coef. & SE & Coef. & SE & N \\
\midrule
Baseline: echo of distinctive words & 12.3 & (0.4) & 2.4 & (1.0) & 14,331 \\
Authorship share of traceable words & 11.7 & (0.4) & 2.0 & (1.0) & 14,292 \\
Overlap with all own content words & 13.1 & (0.4) & 2.3 & (1.0) & 14,331 \\
Echo of distinctive word pairs & 12.0 & (0.4) & 2.3 & (1.0) & 14,331 \\
Number of distinctive words echoed (log) & 13.5 & (0.4) & 2.2 & (1.0) & 14,331 \\
Baseline + opinion length and distinctive-word count & 11.7 & (0.4) & 2.2 & (1.0) & 14,331 \\
Baseline + coincidental echo (other groups) & 12.6 & (0.5) & 1.8 & (1.3) & 8,744 \\
Baseline + echo in the losing drafts & 8.6 & (0.7) & 2.6 & (1.0) & 14,331 \\
Baseline + embedding similarity to statement & 10.3 & (0.4) & 2.2 & (1.0) & 14,331 \\
Baseline + sentence-level semantic coverage & 9.7 & (0.6) & 2.3 & (1.0) & 14,331 \\
Baseline + both semantic measures & 10.1 & (0.6) & 2.2 & (1.0) & 14,331 \\
Echo excluding words in others' critiques & 11.7 & (0.4) & 2.4 & (1.0) & 14,324 \\
Baseline + zero-echo indicator & 9.6 & (0.5) & 2.3 & (1.0) & 14,331 \\
Respondents with strict rankings & 11.6 & (0.5) & 3.3 & (1.2) & 11,741 \\
Groups of five voters only & 12.1 & (0.5) & 3.2 & (1.2) & 10,342 \\
Elections without simulated members & 12.2 & (0.5) & 2.3 & (1.2) & 11,188 \\
Evaluation cohorts only & 12.8 & (0.5) & 1.9 & (1.4) & 7,954 \\
Statement and participant-session fixed effects & 10.7 & (0.5) & 3.7 & (1.1) & 14,331 \\
Statement and worker fixed effects & 10.6 & (0.5) & 3.2 & (1.1) & 14,331 \\
First session per worker only & 12.3 & (0.5) & 3.0 & (1.2) & 11,545 \\
\bottomrule
\end{tabular}

\par\vspace{4pt}
\begin{minipage}{0.95\textwidth}\footnotesize
\emph{Notes.} Each row estimates perceived influence on the listed text measure (standardized), electoral success and a
pivotal ballot, with statement fixed effects unless noted. Coincidental echo: echo of the member's distinctive words in
AI statements written for other groups on the same question (subsample of questions discussed by several groups). Echo
in the losing drafts: mean echo across the three drafts that lost the election. Respondents with strict rankings: the
respondent ranked all four drafts without ties. Coefficients in percentage points; standard errors clustered by group
and by person.
\end{minipage}
\end{table}

Table~\ref{tab:cohorts} estimates the same model separately in each experimental cohort. The cohorts used
different model versions, questions and recruitment channels, yet the echo coefficient ranges only from
\CohortEchoMin{} to \CohortEchoMax{} points per standard deviation, and the association with electoral success is
small in every cohort.

\begin{table}[H]
\centering
\caption{Echo and vote coefficients by experimental cohort.}
\label{tab:cohorts}
\small
\begin{tabular}{lcccccc}
\toprule
 & & Perceived & \multicolumn{2}{c}{Echo (per SD)} & \multicolumn{2}{c}{Electoral success} \\
Cohort & Responses & influence (\%) & Coef. & SE & Coef. & SE \\
\midrule
Training-data collection & 6,377 & 65.4 & 11.7 & (0.6) & 2.9 & (1.5) \\
Evaluation 1 & 1,996 & 62.7 & 13.0 & (1.0) & 2.5 & (2.7) \\
Evaluation 2 & 2,316 & 64.8 & 11.4 & (1.0) & 0.1 & (2.5) \\
Evaluation 3 (new questions) & 1,550 & 66.3 & 11.6 & (1.4) & 1.6 & (3.3) \\
Critique exclusion & 1,072 & 66.8 & 12.9 & (1.2) & 5.5 & (3.6) \\
Virtual citizens' assembly & 1,020 & 63.7 & 15.3 & (1.2) & 3.9 & (3.6) \\
\bottomrule
\end{tabular}

\par\vspace{4pt}
\begin{minipage}{0.95\textwidth}\footnotesize
\emph{Notes.} Statement fixed effects; echo standardized with the main-sample standard deviation. Coefficients in
percentage points; standard errors clustered by group and by person.
\end{minipage}
\end{table}

Table~\ref{tab:minority} supports Section~\ref{sec:minority}. Column 1 gives the within-statement gap between minority
and majority members, and columns 2 and 3 add echo and pre-election agreement. Column 4 lets the echo slope differ for
minority members, column 5 adds controls for agreement and the extremity of the prior position, and column 6 codes
echo as any reuse versus none.

\begin{table}[H]
\centering
\caption{Minority position, echo, and perceived influence.}
\label{tab:minority}
\small
\begin{tabular}{lcccccc}
\toprule
 & (1) & (2) & (3) & (4) & (5) & (6) \\
\midrule
Minority position & $-$18.5 & $-$16.8 & $-$7.8 & $-$15.5 & $-$7.0 & $-$20.4 \\
 & (1.5) & (1.4) & (1.3) & (1.4) & (1.3) & (2.4) \\[2pt]
Echo (per SD) &  & 10.9 & 9.1 & 9.7 & 8.4 &  \\
 &  & (0.4) & (0.4) & (0.5) & (0.5) &  \\[2pt]
Echo $\times$ minority &  &  &  & 9.8 & 6.0 &  \\
 &  &  &  & (1.4) & (1.3) &  \\[2pt]
Any echo &  &  &  &  &  & 19.2 \\
 &  &  &  &  &  & (1.2) \\[2pt]
Any echo $\times$ minority &  &  &  &  &  & 4.1 \\
 &  &  &  &  &  & (2.9) \\[2pt]
Agreement with statement (1--7) &  &  & 10.2 &  & 10.1 &  \\
 &  &  & (0.4) &  & (0.4) &  \\[2pt]
Extremity of prior position &  &  &  &  & 0.3 &  \\
 &  &  &  &  & (0.7) &  \\[2pt]
Electoral success (top choice won) &  &  &  & 3.1 & $-$0.8 & 3.3 \\
 &  &  &  & (1.1) & (1.1) & (1.1) \\[2pt]
Own ballot was pivotal &  &  &  & 1.1 & $-$0.2 & 1.5 \\
 &  &  &  & (1.5) & (1.4) & (1.5) \\[2pt]
\midrule
Statement fixed effects & Yes & Yes & Yes & Yes & Yes & Yes \\
Responses & 11,712 & 11,712 & 11,634 & 11,712 & 11,634 & 11,712 \\
\bottomrule
\end{tabular}

\par\vspace{4pt}
\begin{minipage}{0.95\textwidth}\footnotesize
\emph{Notes.} Main-sample responses with a classified prior position (\NMinGroups{} groups). Linear probability models
with statement fixed effects; coefficients in percentage points (agreement and extremity: per scale point). Any echo:
at least one of the member's distinctive words appears in the statement. Standard errors clustered by group and by
person.
\end{minipage}
\end{table}

Table~\ref{tab:balance} checks the tied-election design. Each row regresses a characteristic fixed before the
election, such as the length of the member's opinion or the side they took on the question, on the drawn draft's echo
and electoral success, with the same controls as Table~\ref{tab:lottery}. None of the coefficients is large relative
to its standard error, so the balance checks did not detect clear associations between the draw and these
characteristics.

\begin{table}[H]
\centering
\caption{Balance of predetermined characteristics in the tied elections.}
\label{tab:balance}
\small
\begin{tabular}{lccccc}
\toprule
 & \multicolumn{2}{c}{Echo in the winner} & \multicolumn{2}{c}{Electoral success} & \\
Predetermined characteristic & Coef. & SE & Coef. & SE & N \\
\midrule
Length of own opinion (words) & 1.712 & (1.778) & $-$1.522 & (1.226) & 2,767 \\
Distinctive own words & 0.693 & (0.508) & $-$0.301 & (0.357) & 2,767 \\
Minority position before deliberation & 0.005 & (0.026) & 0.014 & (0.021) & 2,220 \\
Extremity of prior position (0--3) & $-$0.045 & (0.059) & 0.074 & (0.042) & 2,761 \\
Coincidental echo in other groups' statements & $-$0.006 & (0.005) & 0.002 & (0.004) & 1,684 \\
\bottomrule
\end{tabular}

\par\vspace{4pt}
\begin{minipage}{0.95\textwidth}\footnotesize
\emph{Notes.} Each row regresses a characteristic fixed before the election on the realized echo of the winner and
electoral success, with the same expectation controls and statement fixed effects as Table~\ref{tab:lottery}. Standard
errors clustered by group and by person.
\end{minipage}
\end{table}

\end{document}